\documentclass[journal]{IEEEtran}
\usepackage{amsmath,amssymb,amsfonts}
\usepackage{mathtools}
\usepackage{glossaries}
\usepackage{algorithmic}
\usepackage{algorithm}
\usepackage{array}
\usepackage{textcomp}
\usepackage{stfloats}
\usepackage{url}
\usepackage{verbatim}
\usepackage{bm}
\usepackage{graphicx}
\usepackage{siunitx}
\usepackage{cite}
\usepackage{cancel}
\usepackage{optidef}

 \usepackage{scalerel}
 \usepackage{tikz}
\usetikzlibrary{svg.path} 
\usetikzlibrary{plotmarks,shapes.geometric,shapes.misc}
\usepackage{hyperref}
\usepackage{pgfplots}
\usepgfplotslibrary{groupplots}
\usetikzlibrary{calc}
\usepackage{pgfplotstable}
\usepackage{booktabs}
\usepackage{array}
\usetikzlibrary{patterns}
\pgfplotsset{compat=1.18}\usetikzlibrary{calc}
\usepackage{pgfplotstable}
\usepackage{booktabs}   
\usepackage{array}      
\usepackage{pgfplots}
\usepackage{pgfplotstable}
\usetikzlibrary{patterns}
\pgfplotsset{compat=1.18}
\usepackage[T1]{fontenc}
\pgfplotstableset{col sep=comma}

\usepackage{subcaption}
\pgfplotsset{
  every axis/.append style={
    font=\footnotesize, line width=0.8pt,
    tick label style={font=\footnotesize}, label style={font=\footnotesize},
    legend style={font=\footnotesize, draw=none, fill=none},
    axis line style={line width=0.6pt},
    grid style={line width=0.2pt, draw=gray!25},
    title style={font=\footnotesize},
  },
}

\DeclareMathVersion{figtimes}
\SetSymbolFont{operators}{figtimes}{OT1}{ptm}{m}{n}
\SetSymbolFont{letters}{figtimes}{OML}{ztmcm}{m}{it}
\SetMathAlphabet{\mathrm}{figtimes}{OT1}{ptm}{m}{n}
\newcommand{\FigTimes}{\mathversion{figtimes}}
\tikzset{every picture/.append style={execute at begin picture={\FigTimes}}}

\newcommand{\ResLegFont}{\footnotesize}

\newlength{\ResLegWidth}

\tikzset{
  res cell budget/.style={pattern=north east lines, pattern color=gray!65},
  res cell nonstd/.style={pattern=crosshatch, pattern color=gray!65},
}

\tikzset{
  res legend box/.style={draw, line width=0.4pt, inner sep=2pt, fill=white,
    align=center, font=\ResLegFont},
}
\pgfplotsset{
  res legend/.style={legend style={font=\ResLegFont, draw=none, fill=none,
      /tikz/every even column/.append style={column sep=0.15cm}}},
  res subcaption/.style={title style={at={(0.5,0)}, anchor=north,
      yshift=-#1, font=\footnotesize}},
  res subcaption/.default={1.1cm},
  res cell labels/.style={every node near coord/.append style={
      font=\footnotesize, text=black, anchor=center, inner sep=0.5pt}},
}
\definecolor{orcidlogocol}{HTML}{A6CE39}

\tikzset{
  orcidlogo/.pic={
    \fill[orcidlogocol] svg{M256,128c0,70.7-57.3,128-128,128C57.3,256,0,198.7,0,128C0,57.3,57.3,0,128,0C198.7,0,256,57.3,256,128z};
    \fill[white] svg{M86.3,186.2H70.9V79.1h15.4v48.4V186.2z}
                 svg{M108.9,79.1h41.6c39.6,0,57,28.3,57,53.6c0,27.5-21.5,53.6-56.8,53.6h-41.8V79.1z M124.3,172.4h24.5c34.9,0,42.9-26.5,42.9-39.7c0-21.5-13.7-39.7-43.7-39.7h-23.7V172.4z}
                 svg{M88.7,56.8c0,5.5-4.5,10.1-10.1,10.1c-5.6,0-10.1-4.6-10.1-10.1c0-5.6,4.5-10.1,10.1-10.1C84.2,46.7,88.7,51.3,88.7,56.8z};
  }
}

\newcommand\orcidicon[1]{\href{https://orcid.org/#1}{\mbox{\scalerel*{
\begin{tikzpicture}[yscale=-1,transform shape]
\pic{orcidlogo};
\end{tikzpicture}
}{|}}}}

\newacronym{3gpp}{3GPP}{3rd Generation Partnership Project}
\newacronym{5g}{5G}{Fifth-Generation}
\newacronym{5gc}{5GC}{5G Core}
\newacronym{af}{AF}{Ambiguity Function}
\newacronym{awgn}{AWGN}{Additive White Gaussian Noise}
\newacronym{cdf}{CDF}{Cumulative Distribution Function}
\newacronym{cn}{CN}{Core Network}
\newacronym{cp}{CP}{Cyclic Prefix}
\newacronym{crlb}{CRLB}{Cramér-Rao Lower Bound}
\newacronym{csi-rs}{CSI-RS}{Channel State Information Reference Signal}
\newacronym{cut}{CUT}{Cell Under Test}
\newacronym{dmrs}{DMRS}{DeModulation Reference Signal}
\newacronym{fft}{FFT}{Fast Fourier Transform}
\newacronym{gnb}{gNB}{next-generation Node B}
\newacronym{hst}{HST}{High-Speed Train}
\newacronym{ifft}{IFFT}{Inverse FFT}
\newacronym{isac}{ISAC}{Integrated Sensing And Communication}
\newacronym{islr}{ISLR}{Integrated Sidelobe Level Ratio}
\newacronym{mr}{MR}{Multi-Resource}
\newacronym{ng-ran}{NG-RAN}{Next-Generation Radio Access Network}
\newacronym{nr}{NR}{New Radio}
\newacronym{oai}{OAI}{OpenAirInterface}
\newacronym{ofdm}{OFDM}{Orthogonal Frequency Division Multiplexing}
\newacronym{pdsch}{PDSCH}{Physical Downlink Shared CHannel}
\newacronym{prb}{PRB}{Physical Resource Block}
\newacronym{prs}{PRS}{Positioning Reference Signals}
\newacronym{pslr}{PSLR}{Peak to Sidelobe Level Ratio}
\newacronym{qam}{QAM}{Quadrature Amplitude Modulation}
\newacronym{qpsk}{QPSK}{Quadrature Phase Shift Keying}
\newacronym{ran}{RAN}{Radio Access Network}
\newacronym{rcs}{RCS}{Radar Cross Section}
\newacronym{re}{RE}{Resource Element}
\newacronym{rmse}{RMSE}{Root Mean Square Error}
\newacronym{rs}{RS}{Resource Set}
\newacronym{scs}{SCS}{Sub-Carrier Spacing}
\newacronym{sct}{SCT}{Successive Target Cancellation}
\newacronym{sdr}{SDR}{Software Defined Radio}
\newacronym{si}{SI}{Self-Interference}
\newacronym{snr}{SNR}{Signal-to-Noise Ratio}
\newacronym{sr}{SR}{Single Resource}
\newacronym{tdd}{TDD}{Time Division Duplexing}
\newacronym{ue}{UE}{User Equipment}

\begin{document}

\bstctlcite{IEEEexample:BSTcontrol}

\title{\fontsize{22.5pt}{28pt}\selectfont 5G NR-Compliant Sensing Optimization for PRS-based Downlink ISAC with Full-Stack Experimental Validation}

\author{\IEEEauthorblockN{
Salvatore Carbonara~\orcidicon{0009-0005-3200-0093}, \IEEEmembership{Member,~IEEE}, 
Daniele Pugliese~\orcidicon{0000-0001-6436-2359},~\IEEEmembership{Member,~IEEE},
Alessio~Fascista~\orcidicon{0000-0001-6645-6391},~\IEEEmembership{Senior Member,~IEEE}, 
Angelo Coluccia~\orcidicon{0000-0001-7118-9734}, \IEEEmembership{Senior Member,~IEEE}, 
 and~Gennaro~Boggia~\orcidicon{0000-0002-0883-3045}, \IEEEmembership{Senior Member,~IEEE}}
\thanks{S. Carbonara, D. Pugliese, A. Fascista, and G. Boggia are with the Department of Electrical and Information Engineering (DEI), Politecnico di Bari, 70126 Bari, Italy (e-mail: name.surname@poliba.it) and with Consorzio Nazionale Interuniversitario per le Telecomunicazioni (CNIT), 43124 Parma, Italy. 
A. Coluccia is with the Department of Engineering for Innovation, Università del Salento, 73100 Lecce, Italy (email: angelo.coluccia@unisalento.it). 
}}

\markboth{\tiny This work has been submitted to the IEEE for possible publication. Copyright may be transferred without notice, after which this version may no longer be accessible.}
{Shell \MakeLowercase{\textit{et al.}}: A Sample Article Using IEEEtran.cls for IEEE Journals}

\maketitle

\begin{abstract}
Adhering to the Integrated Sensing and Communication (ISAC) vision, 5G NR standardized Positioning Reference Signals (PRSs). While PRSs can be repurposed for sensing, existing approaches are based on unoptimized Single-Resource (SR) vanilla schemes, which do not consider inherent trade-offs due to communication and energy constraints, or require to modify the protocol stack. In this paper, we propose a fully 5G NR-compliant framework to optimize the PRS allocation for monostatic sensing. We formulate two optimization problems to either identify the allocation with best sensing performance under a resource budget, or minimize the energy consumption under a controlled sensing degradation. To this aim, we provide a complete mathematical formalization of the PRS parameter space, derive the Ambiguity Function (AF), and propose a bi-objective optimization cost that jointly considers AF-based metrics for target detection (to keep sidelobe levels under control) and a metric for parameter estimation (range and velocity) that surrogates the oracle Cram\'er-Rao bounds. We put forward the idea of Multi-Resource (MR) PRS allocation, which generalizes conventional SR by introducing additional degrees of freedom for waveform design. Unfortunately, resolution of the optimization problems entails exhaustive exploration of an extremely large feasible solution (fully standard-compliant) parameter space. To overcome its intractable computational complexity, we devise theoretically-grounded search strategies (for both SR and MR) that retain the relevant design degrees of freedom while substantially reducing the search space, which makes it possible to resolve the formulated optimization problems. The intriguing properties of the found solutions are analyzed in terms of the Pareto front to highlight the intrinsic trade-offs at play under our bi-objective framework. Furthermore, for multi-target detection, successive cancellation is enhanced by a clustering approach that suppresses residual same-lobe detections caused by imperfect cancellation. 
Numerical results show that the proposed approach outperforms the best SR benchmark in terms of both target detection and parameter estimation, and also enables energy saving with minimal performance loss. The approach is experimentally validated on a full-stack 5G testbed with OpenAirInterface, software-defined radios, and an advanced channel emulator.
\end{abstract}

\begin{IEEEkeywords} 
Integrated Sensing and Communication (ISAC), Waveform Design, 5G Standard-Compliant, Software-Defined Radio, Positioning Reference Signals (PRS)
\end{IEEEkeywords}

\section{Introduction}\label{sec:1_intro}
Driven by the growing momentum of the \gls{isac} paradigm~\cite{Henk2025Intro,Prelcic2024Intro},
\gls{3gpp} has identified a broad range of relevant use cases 
and introduced a dedicated \gls{isac} channel model in Release~19 
of the \gls{5g} standard, while native \gls{isac} support in \gls{nr} is planned for Release~20~\cite{3GPP_TR38765}. 
Although different approaches have been proposed for \gls{isac} waveform design, based e.g. on radar-like signals~\cite{temiz2026fmcwbasedintegratedsensingcommunication, YAO202sensingCentric, Temiz2023sensingCentricComm} or dual-function radar communication~\cite{Liu2018DFRC,Furkan2021DFRC,Pulkkien2024DFRC,Dokhanchi2021DFRC}, adoption of standardized communication or control signals already transmitted to users~\cite{Geiger2026Comm, MikkoOFDMradar} offers major advantages owing to the reuse of existing communication infrastructures~\cite{DownlinkISAC_Carbonara,11442774}.
Furthermore, the \gls{5g} standard already defines several reference signals, including \gls{dmrs}, \gls{csi-rs}, and \gls{prs}, which exhibit structured and highly configurable time--frequency allocations that can be exploited for sensing purposes. While \gls{dmrs} and \gls{csi-rs} are primarily designed to support communication-related functions such as demodulation and channel-state acquisition, \gls{prs} are specifically introduced for positioning and can be repurposed for sensing. Moreover, differently from communication signals, \gls{prs} can be broadcast by the base station even when no users are connected. 

A feasibility analysis of \gls{prs}-based sensing is presented in \cite{5GPRS-BasedSensing-Ambiguity}, where their \gls{af} is investigated and the corresponding \gls{crlb} is derived, showing that the favorable auto- and cross-correlation properties of \gls{prs} make them effective for monostatic sensing. However, the impact of the different \gls{prs} allocations, obtained by different choices of the parameters allowed by the standard, is not investigated.
In \cite{RemoteRadioFrequency5SensingBasedonGNewRadioPositioningReferenceSignals} only a limited subset of configurations is compared, in the context of \gls{hst}.
Other works exploit \gls{prs} together with other standardized signals such as  \gls{dmrs}, \gls{csi-rs}, and \gls{pdsch} \cite{MultipleReferenceSignalsCollaborativeSensingforISAC,SuperpositionofPRSandPDSCHforISACSystemSpectralEfficiencyEnhancementandRangeAmbiguityElimination,LeveragingPRSandPDSCHforISAC,DopplerAmbiguityEliminationUsing5GSignalsinIntegratedSensingandCommunication} to overcome the limitations of the sparse \gls{prs} structure: 
indeed, \gls{prs} occupy only a fraction of the time--frequency resources, resulting in a sparse and comb-like allocation that introduces a loss of coherent processing gain and gives rise to range--Doppler ambiguities and ghost targets, i.e., spurious replicas of the true target that appear at shifted range or velocity bins due to the periodic structure of the allocation~\cite{Stepped-CarrierOFDM-RadarProcessingScheme}. 
However, these approaches modify the time--frequency allocation of the combined signals, thereby departing from the standard. Moreover, they rely on signals, such as \gls{pdsch} and its associated \gls{dmrs}, that are transmitted only when downlink traffic is scheduled to active users; consequently, their availability and time-frequency allocations are dictated by the scheduler and by the instantaneous traffic load, rather than by sensing requirements---with sensing that may even become unavailable in low-traffic conditions. 
In \cite{MikkoPRS} an irregular subcarrier allocation is proposed to mitigate ghost targets, again at the expense of standard compliance. Alternatively, ghost targets can be mitigated directly at the estimation stage through successive cancellation \cite{AmbiguityEliminationviaSuccessiveEstimationinISACSystemswithReferenceSignals}.

In summary, existing approaches tend to sacrifice standard compliance, by rearranging the \gls{prs} allocation \cite{MikkoPRS} or by combining them with other signals (whose availability is also dictated by the scheduler) through non-standard allocations  \cite{MultipleReferenceSignalsCollaborativeSensingforISAC,SuperpositionofPRSandPDSCHforISACSystemSpectralEfficiencyEnhancementandRangeAmbiguityElimination,LeveragingPRSandPDSCHforISAC,DopplerAmbiguityEliminationUsing5GSignalsinIntegratedSensingandCommunication}.  
The goal of this paper is instead to  investigate
\gls{prs}-based sensing without altering the 5G NR protocol stack, fully reusing the standardized \gls{prs} parametrization, while optimizing the performance in terms of target detection and estimation of its parameters (range and velocity). The entailed trade-offs in terms of energy consumption are also of concern. More specifically, our main contributions are  as follows:
\begin{itemize}
    \item 
    After providing the necessary background on signal models and processing, including self-interference mitigation and channel matrix estimation (Sec.~\ref{sec:background}),
    we formulate two optimization problems P1 and P2 to either identify the PRS allocation with best sensing performance under a resource budget, or minimize the energy consumption under a controlled sensing degradation (Sec.~\ref{sec:III-A}), so obtaining a combined detection–estimation score. 
    \item To solve them, we first provide a complete mathematical formalization of the \gls{prs} parameter space for strict standard compliance (Sec.~\ref{subsec:2_3_prs_def}). Then, we derive the \gls{af} associated with a standard-compliant \gls{prs} allocation (Sec.~\ref{sec:IV-A}) and introduce a bi-objective optimization cost that jointly considers \gls{af}-based metrics for target detection and a \gls{crlb}-based metric for range and velocity estimation (Sec.~\ref{sec:IV-B}-\ref{sec:IV-C}). To overcome the fact that the \glspl{crlb} depend on unknown quantities, a suitable surrogate function is identified that preserves the relevant
    estimation accuracy information. 

    \item Problem P1,  with the aforementioned combined detection--estimation score and subject to a number of constraints dictated by standard compliance, is investigated in a \gls{mr} setting (Sec.~\ref{sec:IV-C}). Within the latter, multiple \gls{prs} are displaced in time and frequency through modification of appropriate parameters, so  generalizing the conventional \gls{sr} case that is therefore taken as a benchmark for \gls{prs}-based sensing.
    \item  Since exhaustive exploration of the full standard-compliant parameter space is computationally intractable, we  devise theoretically-grounded search
    strategies for both \gls{sr} and \gls{mr} allocations that retain the  design degrees of freedom while substantially reducing the search space (Sec.~\ref{sec:IV-D}). 
    The intriguing properties of the feasible solutions of this bi-objective problem are analyzed in terms of the Pareto front, highlighting the intrinsic trade-offs at play. Solutions of the P2 problem are also investigated. 
    \item 
    As to multi-target detection, we enhance an earlier scheme built on successive cancellation  by
    introducing a clustering strategy specifically designed to mitigate
    residual detections generated by imperfect target cancellation
    (Sec.~\ref{sec:5_sensing}). By grouping multiple detections
    associated with the same range--Doppler lobe, the proposed procedure
    suppresses duplicate target declarations and substantially reduces
    the resulting false-alarm rate.
    \item 
    We conduct an extensive assessment in a monostatic full-duplex setting, covering both single- and multi-target scenarios
    and evaluating the proposed framework in terms of ambiguity
    properties, detection capability, range/velocity estimation accuracy,
    and energy efficiency (Sec.~\ref{sec:numerical_results}). Beyond simulation-based evaluation, we further validate the proposed approach on a full-stack experimental 5G testbed built upon OpenAirInterface, \glspl{sdr}, and an advanced channel emulator reproducing realistic propagation conditions (Sec.~\ref{sec:exp}).
\end{itemize}

\section{Background}\label{sec:background}

\subsection{5G NR Waveform and Frame Structure}\label{sec::2a}

Since the rationale of this paper is to design optimized \gls{prs} waveforms while guaranteeing \gls{5g}  standard compliance, we preliminarily review  \gls{ng-ran} physical layer aspects, focusing on its time--frequency resource structure.

\gls{5g} systems primarily adopt \gls{cp}-\gls{ofdm} as 
modulation and multiplexing scheme~\cite{zaidi2016waveform,giordani2019tutorial},
mapping modulated symbols onto 
a set of orthogonal subcarriers, equally spaced by a \gls{scs} $\Delta f$. 
A \gls{cp} of duration $T_\mathrm{CP}$ is prepended to the \gls{ofdm} symbol, to mitigate inter-symbol interference and preserve subcarrier 
orthogonality in multipath propagation environments. Denoting by $T \!\!= \!\!1/{\Delta f}$ the useful 
\gls{ofdm} symbol duration, the 
addition of the \gls{cp} results in an overall symbol duration 
 $T_\mathrm{S} = T + T_\mathrm{CP}$.

This time-frequency structure represents the so-called \emph{5G Resource Grid}, with the smallest allocatable resource unit, defined as the intersection of one subcarrier and one \gls{ofdm} symbol, named \gls{re}. 
In the frequency domain, $N_{\mathrm{SC}}^{ \mathrm{PRB}} = 12$ consecutive subcarriers constitute a \glspl{prb}. We denote by 
$N_{\mathrm{PRB}}$ the number of \glspl{prb}. 
In time, transmissions are organized into \emph{radio frames} of $\SI{10}{ms}$, which in turn consist of 10 \emph{subframes}, each lasting $\SI{1}{ms}$.  
The latter are further divided into $N_{\mathrm{slot}} = 2^{\mu}$ slots, each of which consists of $N^{\mathrm{slot}}_{\mathrm{sym}}$ \gls{ofdm} symbols, equal to 14 for the standard \gls{cp} configuration.
Moreover, $\mu \in \{0, 1, \dots, 6\}$ represents the so-called \emph{numerology} index, which according to the flexible time- and frequency-domain parameters introduced in \gls{5g} \gls{nr}, also dictates the \gls{scs} as $\Delta f = 2^{\mu} \cdot \SI{15}{kHz}$~\cite{3gpp_38211}. 
The overall available bandwidth is then given by $B = \Delta f \, N_{\mathrm{PRB}} \, N^{\mathrm{PRB}}_{\mathrm{SC}}$. We denote by $f_\mathrm{carrier}$ the carrier frequency.

Within a \gls{tdd} framework, 
slots are organized according to a pattern and can be configured as Uplink (U) or Downlink (D)
~\cite{3gpp38213}. 
We define the resulting resource grid---which in turn depends on the specific cell parameters described above---as $\mathbf{X} \in \mathbb{C}^{N\times M}$, where $k \in \{1,\ldots,N\}$ and $m\in\{1,\ldots,M\}$ denote a specific subcarrier and symbol index, respectively.

Hereafter, we denote by $\bm{\theta}_{\mathrm{PRS}}$ the vector collecting all configurable \gls{prs} parameters, organized into a precise hierarchy as discussed later in Sec.~\ref{subsec:2_3_prs_def}. Accordingly, we will denote by $\mathbf{X}(\bm{\theta}_{\mathrm{PRS}}) \in \mathbb{C}^{N\times M}$  the downlink transmitted time--frequency resource grid, 
where \gls{prs} \glspl{re} are assigned according to the hierarchical configuration vector $\bm{\theta}_{\mathrm{PRS}}$.
Finally, we denote by $
\Omega_{\mathrm{PRS}}(\bm{\theta}_{\mathrm{PRS}})$ the complete PRS allocation obtained as the union of
all configured PRS REs, as better explained later. 
$\Omega_{\mathrm{PRS}}(\bm{\theta}_{\mathrm{PRS}})$
completely characterizes the time--frequency allocation of the
transmitted PRS waveform.

\subsection{PRS Transmitted Signal}\label{subsec:3_1_tx_signal}

The transmitted grid can be decomposed~\cite{mikko2021Optimized} as
\begin{equation}
    \mathbf{X}(\bm{\theta}_{\mathrm{PRS}})
=
\mathbf{X}_{\mathrm{PRS}}(\bm{\theta}_{\mathrm{PRS}})
+
\mathbf{X}_{\mathrm{comm}},
\end{equation}
where
$\mathbf{X}_{\mathrm{PRS}}(\bm{\theta}_{\mathrm{PRS}})$
contains the PRS comb structure, 
while $\mathbf{X}_{\mathrm{comm}}$ comprises the communication \glspl{re}, 
encompassing both data and control plane transmissions. 
Moreover, the $(k,m)$-th entry of the PRS grid is given by
\begin{equation}
\!\!\left[\mathbf{X}_{\mathrm{PRS}}(\bm{\theta}_{\mathrm{PRS}})\right]_{k,m}
=
\begin{cases}
b_{\mathrm{PRS}}(q),
&
\!\!(k,m)\in
\Omega_{\mathrm{PRS}}(\bm{\theta}_{\mathrm{PRS}})
\\[2mm]
0,
&
\!\!\text{otherwise}
\end{cases}
\label{eq:x_prs}
\end{equation}
with each active resource element having unit modulus, i.e., $|[\mathbf{X}_{\mathrm{PRS}}(\bm{\theta}_{\mathrm{PRS}})]_{k,m}| = 1 \, \forall(k,m) \in \Omega_{\mathrm{PRS}}(\bm{\theta}_{\mathrm{PRS}})$.
Similarly, the $(k,m)$-th entry of $\mathbf{X}_{\mathrm{comm}}$ 
is defined as
\begin{equation}
\left[\mathbf{X}_{\mathrm{comm}}\right]_{k,m} =
    \begin{cases}
        b_{\mathrm{comm}} & (k,m) \in \Omega_{\mathrm{comm}} \\
        0               & \text{otherwise}
    \end{cases}
\end{equation}
where $b_{\mathrm{comm}} \in \mathbb{C}$ denotes a communication 
symbol drawn from a \gls{qpsk} or $M$-\gls{qam} constellation, 
and $\Omega_{\mathrm{comm}}$ is the set of \glspl{re} allocated to 
downlink communication and satisfies the condition $\Omega_{\mathrm{comm}} \cap \Omega_{\mathrm{PRS}}(\bm{\theta}_{\mathrm{PRS}}) = \varnothing$, i.e., \gls{prs} symbols are only transmitted on 
\glspl{re} not already occupied by communication signals. 
$\Omega_{\mathrm{comm}}$
depends on the scheduling decisions based on the availability of  users to communicate with, and is  generally unknown a priori.

Following \gls{ifft} and \gls{cp} insertion, we can thus give the complete
time-domain transmitted waveform (before power amplification by $P_\mathrm{TX}$ and upconversion to $f_\text{carrier}$)~\cite{Pucci2022SystemLevel,Sturm} as a function of the
PRS configuration vector as
\begin{equation}
x(t;\bm{\theta}_{\mathrm{PRS}})
=
\sum_{m=0}^{M-1}
\sum_{k=0}^{N-1}
[\mathbf{X}(\bm{\theta}_{\mathrm{PRS}})]_{k,m}
\,s_{k,m}(t),
\label{eq:tx_waveform}
\end{equation}
where $s_{k,m}(t)$ is the OFDM basis function associated with the
\(k\)-th subcarrier and the \(m\)-th OFDM symbol, defined as
\begin{equation}
s_{k,m}(t)
=
e^{j2\pi f_k(t-mT_S)}
\sum_{g\in\{\mathrm{CP},\mathrm{O}\}}
C_{g,k}\,
\Pi_{g,m}(t).
\label{eq:ofdm_basis}
\end{equation}
Here, $f_k=k\Delta f$, while the coefficients associated with the CP
and useful-symbol intervals are
\begin{equation}
C_{\mathrm{CP},k}
=
e^{j2\pi f_kT},
\qquad
C_{\mathrm{O},k}
=
e^{-j2\pi f_kT_{\mathrm{CP}}},
\label{eq:ofdm_coefficients}
\end{equation}
while
\begin{equation}
\Pi_{g,m}(t)
=
\operatorname{rect}
\left(
\frac{t-mT_S-\beta_g}{L_g}
\right)
\label{eq:ofdm_windows}
\end{equation}
models the temporal support of the CP interval
$(g=\mathrm{CP})$ and of the useful OFDM symbol interval
$(g=\mathrm{O})$. The corresponding offsets and durations are
\begin{equation}
\beta_{\mathrm{CP}}=0,\quad
\beta_{\mathrm{O}}=T_{\mathrm{CP}},
\qquad
L_{\mathrm{CP}}=T_{\mathrm{CP}},\quad
L_{\mathrm{O}}=T.
\label{eq:ofdm_window_params}
\end{equation}
The rectangular window is defined as
$\operatorname{rect}(t/T)=1$ for $t\in[0,T]$ and zero otherwise.

Finally, we compute the energy associated with the resource-grid allocation of a PRS-only waveform (i.e., $\mathbf{X}_{\mathrm{comm}} = \mathbf{0}$) which will be used later in the formulation of the optimization problem. When Parseval's theorem is applied to \eqref{eq:tx_waveform} while neglecting the \gls{cp} (which would only introduce approximately a scaling factor depending on $T_{\mathrm{CP}}$) the FFT cancels out the IFFT used to generate the waveform, so the energy depends only on the amplitude of the modulated symbols in $\mathbf{X}_{\mathrm{PRS}}$. Moreover, since each active resource element has unit modulus,  we obtain
\begin{equation}\label{eq:energy_of_PRS}
    \!\!E_{\mathrm{PRS}}(\bm{\theta}_{\mathrm{PRS}}) \!= \!\!\smashoperator{\sum_{(k,m) \in \Omega_{\mathrm{PRS}}(\bm{\theta}_{\mathrm{PRS}})}} \big|[\mathbf{X}_{\mathrm{PRS}}(\bm{\theta}_{\mathrm{PRS}})]_{k,m}\big|^2 \!\!= \!\big|\Omega_{\mathrm{PRS}}(\bm{\theta}_{\mathrm{PRS}})\big|.
\end{equation}
This shows that, for a generic PRS configuration $\bm{\theta}_{\mathrm{PRS}}$, the energy is given by the number of active \glspl{re} on the resource grid. Hence, any change in the PRS configuration affects the energy  through the number of resource elements it allocates.

\subsection{Received ISAC Signal}\label{sec2::RXsignal}
The transmitted waveform
\(x(t;\bm{\theta}_{\mathrm{PRS}})\)
propagates through the  environment and is reflected by the
illuminated targets. Under the considered monostatic ISAC
scenario, the echoed signal is received by the gNB that
originated the transmission and is subsequently processed through
standard OFDM demodulation~\cite{FurKan2025Fundamental}, yielding the received resource grid $\mathbf{Y}(\bm{\theta}_{\mathrm{PRS}}) \in \mathbb{C}^{N\times M}$ whose $(k,m)$-th entry is given by
\begin{align}\label{eq:received_grid}
    \![ & \mathbf{Y} (\bm{\theta}_{\mathrm{PRS}})]_{k,m}  \!=\! [\mathbf{Y}_{\text{SI}}(\bm{\theta}_{\mathrm{PRS}})]_{k,m} \nonumber \\
   & + [\mathbf{X}(\bm{\theta}_{\mathrm{PRS}})]_{k,m} \sum_{p=1}^{N_\text{scat}} \alpha_{p} \, 
    e^{j2\pi\left(m T_s f_{d_p} - k \Delta f \tau_{p}\right)} 
      + w_{k,m},
\end{align}
where $\mathbf{Y}_{\text{SI}}(\bm{\theta}_{\mathrm{PRS}})$ accounts for the undesired \gls{si}  
between the transmit and receive chains, the second term represents 
the superposition of echoes from $N_\text{scat}$ dominant 
scatterers, and $w_{k,m}$ denotes additive complex random noise. Each scatterer 
is characterized by a complex attenuation coefficient $\alpha_p$, 
a Doppler shift $f_{d_p}$ induced by relative motion, and a 
propagation delay $\tau_p$. 

\subsection{SI Mitigation and Channel Matrix Estimation}
\gls{si} is a phenomenon inherent to full-duplex systems: 
while the receiver is listening for potential echoes, it also receives the transmitted signal, which can mask weaker echoes from static or quasi-static targets~\cite{Mercier2019StudyofSI,PassiveSuppression,zhang2015full,DigitalSI}. In this work, the two signals $x(t; \bm{\theta}_{\mathrm{PRS}})$ and $y(t; \bm{\theta}_{\mathrm{PRS}})$, after being digitized, are fed into a digital \gls{si} cancellation algorithm. The latter is an adaptive strategy that approximates the actual nonlinear input--output relationship of the \gls{si} channel via a linear combination of suitably chosen basis functions \cite{SI_cancellation}. Following the \gls{si} cancellation stage, the  received and transmitted samples are demodulated to retrieve the received $\mathbf{Y}(\bm{\theta}_{\mathrm{PRS}})$ and the transmitted $\mathbf{X}(\bm{\theta}_{\mathrm{PRS}})$ resource grids, respectively. These grids are then used to compute the channel matrix $\mathbf{F}_\mathrm{CH}(\bm{\theta}_{\mathrm{PRS}}) \in \mathbb{C}^{N \times M}$ through element-wise division of $\mathbf{Y}(\bm{\theta}_{\mathrm{PRS}})$ by $\mathbf{X}(\bm{\theta}_{\mathrm{PRS}})$:
\begin{equation}\label{eq:channel_matrix}
\!\!\!\![\mathbf{F}_\mathrm{CH}(\bm{\theta}_{\mathrm{PRS}})]_{k,m} \!=\!\! \begin{cases}
\!\frac{[\mathbf{Y}(\bm{\theta}_{\mathrm{PRS}})]_{k,m}}{ [\mathbf{X}(\bm{\theta}_{\mathrm{PRS}})]_{k,m}}, \!\!\!\!&(k,m)\!\in\!
\Omega_{\mathrm{PRS}}(\bm{\theta}_{\mathrm{PRS}}), \\
0, \!\!\!\!& \text{otherwise,}
\end{cases}
\!\!\end{equation}
where
\begin{equation}
\frac{[\mathbf{Y}(\bm{\theta}_{\mathrm{PRS}})]_{k,m}}{ [\mathbf{X}(\bm{\theta}_{\mathrm{PRS}})]_{k,m}}
\approx \sum_{p=1}^{N_{\text{scat}}} \alpha_{p} \,
e^{j2\pi\left(m T_{S} f_{d_p} - k \Delta f \tau_{p}\right)}
+ z_{k,m}
\end{equation}
where $z_{k,m}$ denotes the effective noise term resulting from the division.
This processing ensures that only \glspl{re} occupied by \gls{prs} are considered, thereby avoiding division by zero or by null \glspl{re}. Each entry of $\mathbf{F}_{\text{CH}}$ therefore represents a superposition of two-dimensional complex sinusoids in the delay--Doppler domain,  each one associated with a distinct scatterer characterised by its delay $\tau_p$ and Doppler shift $f_{d_p}$. 

\section{Problem Formulation and Formalization of the PRS Parameter Space}\label{sec:prob_form}

\gls{prs} were introduced in 3GPP Release~16 as dedicated downlink signals to overcome the limitations of using generic reference signals for positioning~\cite{10644093}. Their potentially large time-frequency occupancy, together with their favorable correlation properties, makes them particularly attractive for sensing as well. 
However, the flexibility of \gls{prs} parameter configuration allowed by the standard has not been yet fully exploited for optimal sensing. 
Indeed, different arrangements of the \glspl{re} carrying \gls{prs} give rise to different \gls{prs} signal structures in terms of spacing, density, and periodicity---hence, in turn, different ambiguity properties and sensing capabilities. In this work we propose a framework to optimize the allocation of multiple \gls{prs} as a powerful way for sensing waveform design.

\subsection{Formulation of Problems P1 and P2}\label{sec:III-A}

Aimed at obtaining optimized PRS allocation for sensing, but also considering the corresponding energy consumption, we are concerned with the resolution of two optimization problems, P1 and P2.

The goal of P1 is to identify the PRS allocation with best sensing performance under a resource budget, while remaining fully standard-compliant. This can be stated as
\begin{mini!}|s|
  {\bm{\theta}_{\mathrm{PRS}}}
  {\mathcal{S}(\bm{\theta}_{\mathrm{PRS}})}
  {\label{eq:P1}}
  {\mathrm{P1}:\quad}
\addConstraint{\bm{\theta}_{\mathrm{PRS}} \in
\Omega_{\mathrm{PRS}}(\bm{\theta}_{\mathrm{PRS}})} 
\end{mini!}
where $\mathcal{S}(\bm{\theta}_{\mathrm{PRS}})$ is a suitable cost function that must be designed to capture the bi-objective nature of sensing: maximize both the probability of target detection and the accuracy of parameter estimation (range and velocity), which however are in trade-off, as better discussed later.

As to P2, its goal is to minimize the energy consumption under a controlled sensing performance degradation, stated as%
\vspace{-4mm}
\begin{mini!}|s|
  {\bm{\theta}_{\mathrm{PRS}}}
  {E_{\mathrm{PRS}}(\bm{\theta}_{\mathrm{PRS}})}
  {\label{eq:P2}}
  {\mathrm{P2}:\quad}
\addConstraint{\bm{\theta}_{\mathrm{PRS}} \in
\Omega_{\mathrm{PRS}}(\bm{\theta}_{\mathrm{PRS}})} 
\addConstraint{\mathcal{S}(\bm{\theta}_{\mathrm{PRS}}) \leq \epsilon}
\end{mini!}
where $E_{\mathrm{PRS}}(\bm{\theta}_{\mathrm{PRS}})$ has been defined in \eqref{eq:energy_of_PRS} and $\epsilon$ is a chosen threshold that controls the allowed performance degradation.

Resolution of P1 and P2 requires to  formalize the many parameters of the standard and their intricate relationships, which give rise to a parameter-dependent constraint set $\Omega_{\mathrm{PRS}}(\bm{\theta}_{\mathrm{PRS}})$. In the next Sec.~\ref{subsec:2_3_prs_def} we provide such a mathematical formalization under the generalized \gls{mr} scheme. 
Then, Sec. \ref{sec:4_optimization} will map it into optimization constraints, develop a suitable bi-objective cost function $\mathcal{S}(\bm{\theta}_{\mathrm{PRS}})$, and devise reduced-complexity search strategies for both \gls{sr} and \gls{mr}. 

\subsection{Positioning Reference Signals and Parameter Space}\label{subsec:2_3_prs_def}

\begin{figure}[]
    \centering
    \includegraphics[width=0.98\linewidth]{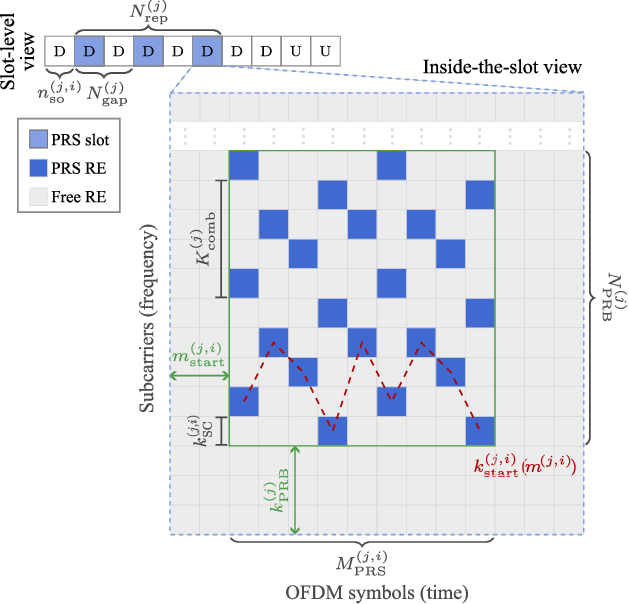}
        \caption{Graphical representation of the \gls{rs} and Resource-specific parameters governing the slot-level placement and intra-slot time-frequency allocation of the
$i$-th \gls{prs} Resource within the $j$-th \gls{rs}.}
    \label{fig:prs_confs}
\end{figure}

A distinctive feature of \gls{prs} is their sparse allocation in the frequency domain. Specifically, \gls{prs} \glspl{re} follow a \emph{comb-like} structure
where, within a OFDM symbol, one subcarrier every $K_{\mathrm{comb}}$ is dedicated for PRS, 
while the remaining ones are available for other transmissions~\cite{3gpp_38211,dwivedi2021positioning}. 
This structure reduces signaling overhead, but preserves the correlation properties necessary
for accurate range and velocity estimation~\cite{nikonowicz2024Indoor}. 
In addition to the choice of $K_{\mathrm{comb}}$, the structure of the PRS signals can be configured in a highly flexible manner. 
Specifically, a \gls{prs} transmission is hierarchically organized in \glspl{rs}, indexed as $j\in \{1,\ldots,N_\mathrm{RS}\}$, and repeated with a given periodicity (assumed equal to the TDD pattern slot periodicity $N_{\mathrm{TDD}}$). The $j$-th \gls{rs} further consists of $N_{\mathrm{R}}^{(j)}$ \gls{prs} \emph{Resources}; the $i$-th  Resource within the $j$-th \glspl{rs} is depicted in Fig. \ref{fig:prs_confs}. 
In the terminology of the 3GPP standard, a \gls{prs} Resource represents the elementary configurable unit of a \gls{prs} transmission, identifying a collection of \glspl{re} arranged according to a prescribed time--frequency pattern within a radio frame. This pattern is determined by a combination of tunable parameters belonging to the individual Resource, whose specific details will be discussed in the following.
For notational convenience, we hereafter refer to a slot of
the TDD pattern carrying PRS REs as a \emph{PRS slot}.

We collect all configurable \gls{prs} parameters into the $(6N_{\mathrm{RS}}+5\sum_{j=1}^{N_{\mathrm{RS}}}N_{\mathrm{R}}^{(j)})$-dimensional
hierarchical design vector
\begin{equation}
\bm{\theta}_{\mathrm{PRS}}
=
\left[
\left(\bm{\theta}_{\mathrm{RS}}^{(1)}\right)^{\mathsf{T}},
\left(\bm{\theta}_{\mathrm{RS}}^{(2)}\right)^{\mathsf{T}},
\cdots,
\left(\bm{\theta}_{\mathrm{RS}}^{(N_{\mathrm{RS}})}\right)^{\mathsf{T}}
\right]^{\mathsf{T}},
\label{eq:theta_prs}
\end{equation}
where $\bm{\theta}_{\mathrm{RS}}^{(j)}$ denotes the $(6+5N_{\mathrm{R}}^{(j)})$-dimensional configuration vector
associated with the $j$-th \gls{prs} \gls{rs},  defined as
\begin{equation}
\bm{\theta}_{\mathrm{RS}}^{(j)}
=
\left[
\left(\bm{\theta}_{\mathrm{set}}^{(j)}\right)^{\mathsf{T}},
\left(\bm{\theta}_{\mathrm{R}}^{(j,1)}\right)^{\mathsf{T}},
\cdots,
\left(\bm{\theta}_{\mathrm{R}}^{(j,N_{\mathrm{R}}^{(j)})}\right)^{\mathsf{T}}
\right]^{\mathsf{T}}.
\label{eq:theta_rs}
\end{equation}
Here, the $6$-dimensional vector $\bm{\theta}_{\mathrm{set}}^{(j)}$ collects the parameters
shared by all Resources within the $j$-th \gls{rs}
as
\begin{equation}
\bm{\theta}_{\mathrm{set}}^{(j)}
=
\left[
n_{\mathrm{S}}^{(j)},
N_{\mathrm{rep}}^{(j)},
N_{\mathrm{gap}}^{(j)},
N_{\mathrm{PRB}}^{(j)},
k_{\mathrm{PRB}}^{(j)},
K_{\mathrm{comb}}^{(j)}
\right]^{\mathsf{T}},
\end{equation}
where $n_{\mathrm{S}}^{(j)}$ specifies the index of the first time slot in which \glspl{prs} can be allocated, while $N_{\mathrm{rep}}^{(j)}$ and $N_{\mathrm{gap}}^{(j)}$ jointly
define the temporal footprint by specifying the number of consecutive slots for
each Resource and the slot offset between consecutive repetitions, respectively.
Similarly, $N_{\mathrm{PRB}}^{(j)}$ and
$k_{\mathrm{PRB}}^{(j)}$ determine the 
frequency-domain occupancy 
by defining the number of allocated
\glspl{prb} and the starting \gls{prb} index, respectively.
Finally, $K_{\mathrm{comb}}^{(j)}$ specifies the
spacing between adjacent \gls{prs} \glspl{re} within each
\gls{ofdm} symbol.

As to $\bm{\theta}_{\mathrm{R}}^{(j,i)}$, it denotes the $5$-dimensional vector stacking the parameters of the $i$-th \gls{prs} Resource of the $j$-th \gls{rs}, i.e.,
\begin{equation} \label{eq:res_set}
\bm{\theta}_{\mathrm{R}}^{(j,i)}
=
\left[
n_{\mathrm{ID}}^{(j,i)},
n_{\mathrm{so}}^{(j,i)},
M^{(j,i)}_{\mathrm{PRS}},
m_{\mathrm{start}}^{(j,i)},
k^{(j,i)}_{\mathrm{SC}}
\right]^{\mathsf{T}},
\end{equation}
where $n^{(j,i)}_{\mathrm{ID}}$ uniquely identifies the $i$-th Resource, 
$n^{(j,i)}_{\mathrm{so}}$ is the slot offset with respect to the 
onset of the 
parent \gls{rs} $n_{\mathrm{S}}^{(j)}$, $M^{(j,i)}_{\mathrm{PRS}}$ is 
the number of consecutive \gls{ofdm} symbols allocated for each 
\gls{prs} slot, whose first symbol index is
$m_{\mathrm{start}}^{(j,i)} \in \{0,1,\ldots, N_{\mathrm{sym}}^{\mathrm{slot}}-1\}$, and  $k^{(j,i)}_{\mathrm{SC}}$ is the starting subcarrier offset within
the comb structure of the first allocated \gls{ofdm} symbol. For each parameter, the \gls{5g} standard specifies a range of admissible values, which we report in  Table \ref{tab:prs_parameters}.

We note that, when a \gls{sr} scheme is considered ($N_{\mathrm{R}}^{(j)}=1$) with $N_{\text{gap}}=1$---which is the state-of-the-art in \gls{prs}-based sensing---the allocation is inherently constrained to a slot-wise repetition pattern, with a minimum periodicity of 14 \gls{ofdm} symbols and up to
$M_{\mathrm{PRS}}^{(j,1)}=12$ consecutive active symbols per slot. Such a structure considerably limits the degrees of freedom available for shaping the ambiguity properties of the resulting
waveform. To overcome this limitation without departing from the standard, we propose a scheme that allocates multiple \gls{prs} Resources within the same \gls{rs} ($N_{\mathrm{R}}^{(j)}>1$). Specifically, while Resources belonging to the same \gls{rs} share a common periodicity, frequency allocation, comb size, and repetition pattern, each Resource can be individually configured in terms of slot offset, number and starting index of active \gls{ofdm} symbols, \gls{re} offset, and sequence ID, as illustrated in Fig.~\ref{fig:prs_confs} and detailed in the following. The resulting \gls{mr} allocation thus provides substantially greater flexibility in shaping the overall time-frequency allocation, while preserving full
standard compliance. However, the size of the resulting parameter space greatly increases, and finding the optimal configuration of all allocated \gls{prs}---namely, solving problems P1 and P2---is challenging. Before addressing the construction of a suitable cost function and development of  resolution approaches with tractable complexity, we complete below the parameter space formalization with more detail.

\begin{table}[]
    \centering
    \caption{PRS configuration parameters~\cite{3gpp_38211}.}
    \label{tab:prs_parameters}
    \renewcommand{\arraystretch}{1.4}
    \begin{tabular}{l p{0.21\textwidth} p{0.14\textwidth}}
        \toprule
        \emph{Symbol} & \emph{Description} & \emph{Possible values} \\
        \midrule
        $n_{\mathrm{S}}^{(j)}$ & Index of the first time slot & $\{0,1,\ldots, N_{\mathrm{TDD}}\!-\!1\}$\\[4pt]
        $N^{(j)}_{\mathrm{rep}}$ & Number of \gls{prs} slots & $\{2^i\}^{5}_{i=0}$\\[4pt]
        $N^{(j)}_{\mathrm{gap}}$ & Slot offset between two consecutive \gls{prs} slots & $\{2^i\}^{5}_{i=0}$\\[4pt]
        $N^{(j)}_{\mathrm{PRB}}$ & Number of allocated \glspl{prb} & $\{4i\}^{68}_{i=6}$ \\[4pt]
        $k^{(j)}_{\mathrm{PRB}}$ & Starting \gls{prb} index relative to the carrier resource grid & $\{0,1, \dots, 274 \}$\\[4pt]
        $K^{(j)}_{\mathrm{comb}}$ & Comb size of all \gls{prs} Resources in an RS & $\{2,4,6,12 \}$ \\ 
        $n^{(j,i)}_{\mathrm{ID}}$ & Identifier of the Resource & $\{0,1,\dots,4095 \}$ \\[4pt]
        $n^{(j,i)}_{\mathrm{so}}$ & Slot offset with respect to the starting slot of the \gls{prs} Resource Set &  $\{0,1,\dots, 511\}$ \\[4pt] 
        $M^{(j,i)}_{\mathrm{PRS}}$ & Number of consecutive \gls{ofdm} symbols allocated for each \gls{prs} slot  & $\{1,2,4,6,12\}$\\[4pt] 
        $m^{(j,i)}_{\mathrm{start}}$ & Starting \gls{ofdm} symbol of each \gls{prs} Resource within a slot & $\{0,1,\ldots, N_{\mathrm{sym}}^{\mathrm{slot}}\!-\!1\}$ \\[4pt] 
        $k^{(j,i)}_{\mathrm{SC}}$ & Starting \gls{re} offset in the \gls{ofdm} symbol of each \gls{prs} Resource &  $\{0,1,\dots, K^{(j)}_{\mathrm{comb}}\!-\!1\}$\\
        \bottomrule
    \end{tabular}
\end{table}

Starting from a generic design vector $\bm{\theta}_{\mathrm{PRS}}$, it is possible to determine the allocation of the \gls{prs} \glspl{re} within the $N \times M$ resource grid $\mathbf{X}$, with the set of their time--frequency pairs defining the  set $\Omega_{\mathrm{PRS}}(\bm{\theta}_{\mathrm{PRS}})$ appearing in the constraints of problems P1 and P2.
The explicit construction of $\Omega_{\mathrm{PRS}}(\bm{\theta}_{\mathrm{PRS}})$ proceeds in two steps: first, by identifying the \gls{ofdm} symbols allocated to each PRS Resource (temporal allocation), and then by determining the corresponding set of active subcarriers for each symbol (frequency allocation), as detailed below.

\textit{Temporal Allocation:} Regarding the allocated \gls{ofdm} symbols, let 
$\mathcal{T}^{(j,i)}(\bm{\theta}_{\mathrm{RS}}^{(j)})$ denote the 
set of all symbols occupied by the $i$-th Resource belonging to 
the $j$-th \gls{rs},
i.e.,
\begin{equation}
\begin{split}
   & \mathcal{T}^{(j,i)}(\bm{\theta}_{\mathrm{RS}}^{(j)}) =
    \Bigl\{
        m^{(j,i)}_{\mathrm{start}}+q\,\Bigr\}^{M^{(j,i)}_{\mathrm{PRS}} - 1}_{q=0}
   \\\oplus
    &\Bigl\{\,
          N^{\mathrm{slot}}_{\mathrm{sym}} (n_S^{(j)} + n^{(j,i)}_{\mathrm{so}} + q 
         N^{(j)}_{\mathrm{gap}})
    \Bigr\}_{q=0}^{N^{(j)}_{\mathrm{rep}}-1},
\end{split}
\end{equation}
where $\oplus$ denotes the Minkowski sum, obtained by adding each element of one set to each element of the other set.

\textit{Frequency Allocation:} For every
$m^{(j,i)}\in\mathcal{T}^{(j,i)}(\bm{\theta}_{\mathrm{RS}}^{(j)})$, we define
$\mathcal{F}^{(j,i)}(\bm{\theta}_{\mathrm{RS}}^{(j)},m^{(j,i)})$ as the set of active subcarriers associated with the considered
PRS Resource. To fully comply with the 5G NR comb mapping, we can express it as
\begin{equation}
    \!\!\mathcal{F}^{(j,i)}(\bm{\theta}_{\mathrm{RS}}^{(j)}, m^{(j,i)}) \!=\!  
    \Biggl\{\!k_{\mathrm{start}}^{(j,i)}(m^{(j,i)}) 
          + q\,K^{(j)}_{\mathrm{comb}} \!\!
    \Biggr\}_{q=0}^{\frac{N^{\text{\tiny PRB}}_{ \text{\tiny SC}}N^{(j)}_{\mathrm{PRB}}}{K^{(j)}_{\mathrm{comb}}}-1}\!\!\!\!\!\!\!\!\!\!\!\!\!,
\end{equation}
where the symbol-dependent starting subcarrier is given by
\begin{equation}
\!\!k_{\mathrm{start}}^{(j,i)}(m^{(j,i)}) \!=\! N^{\mathrm{PRB}}_{\mathrm{SC}}k^{(j)}_{\mathrm{PRB}} 
\!+\! \Bigl(\!k^{(j,i)}_{\mathrm{SC}} \!+ k'(l_0)\!\Bigr)\! \bmod \!K^{(j)}_{\mathrm{comb}},
\end{equation}
where 
$k'(l_0)$ is
the comb offset specified in~\cite[Table~7.4.1.7.3-1]{3gpp_38211} as a
function of $K^{(j)}_{\mathrm{comb}}$ and the relative symbol index $l_0 = l - m^{(j,i)}_{\mathrm{start}}$, with 
\begin{equation} 
l \in \{m^{(j,i)}_{\mathrm{start}},\, m^{(j,i)}_{\mathrm{start}}+1,\, 
\dots,\, m^{(j,i)}_{\mathrm{start}} + M^{(j,i)}_{\mathrm{PRS}} - 1\}
\end{equation}
the \gls{ofdm} symbol index within the \gls{prs} slot.
The time--frequency support of the $i$-th \gls{prs} Resource belonging
to the $j$-th \gls{rs} is obtained by combining its temporal and
frequency supports, namely
\begin{equation}
\!\!\!\Omega_{\mathrm{R}}^{(j,i)}
\!=\!
\left\{\!
(k^{(j,i)},m^{(j,i)})
\,\middle|\,
m^{(j,i)}\!\in\!\mathcal{T}^{(j,i)},
k^{(j,i)}\!\in\!\mathcal{F}^{(j,i)}
\!\right\},
\label{eq:OmegaR}
\end{equation}
where each ordered pair $(k^{(j,i)},m^{(j,i)})$ identifies an active PRS \gls{re} allocated to the considered PRS Resource (dependency on $\bm{\theta}_{\mathrm{RS}}^{(j)}$ omitted for conciseness).
Finally, the complete PRS allocation support is the union of
all configured PRS Resources,
\begin{equation}
\Omega_{\mathrm{PRS}}(\bm{\theta}_{\mathrm{PRS}})
=
\bigcup_{j=1}^{N_{\mathrm{RS}}}
\;
\bigcup_{i=1}^{N_{\mathrm{R}}^{(j)}}
\Omega_{\mathrm{R}}^{(j,i)},
\label{eq:OmegaPRS}
\end{equation}
which completely characterizes the time--frequency allocation of the
transmitted PRS waveform. This is fundamental for the resolution of problems P1 and P2, and will be further developed into explicit constraints in Sec. \ref{sec:4_optimization}.

Each \gls{prs} \gls{ofdm} symbol carries a length-$31$ Gold sequence to guarantee favorable auto- and cross-correlation properties.
Following TS~38.211~\cite{3gpp_38211}, the initialization value of the Gold
sequence for the $i$-th \gls{prs} Resource within the $j$-th
\gls{rs} is 
\begin{align}
c^{(j,i)}_{\mathrm{init}} &= \Bigl(2^{22} \left\lfloor \frac{n^{(j,i)}_{\mathrm{ID}}}{1024} 
   \right\rfloor + 2^{10}(N^{\mathrm{slot}}_{\mathrm{sym}}\, n + l + 1) \times 
    \\ & \bigl(2(n^{(j,i)}_{\mathrm{ID}} \bmod 2^{10}) + 1\bigr) + (n^{(j,i)}_{\mathrm{ID}} \bmod 2^{10})\Bigr) \bmod 2^{31}, \nonumber
\end{align}
where $n \in \{0,\ldots,N_{\mathrm{slot}}-1\}$ is the slot index within the radio frame.
The generated binary
sequence is subsequently mapped onto \gls{qpsk} constellation symbols as
\begin{equation}
b_{\mathrm{PRS}}(q) = \frac{1}{\sqrt{2}}\bigl(1 - 2c(2q)\bigr) + 
\frac{j}{\sqrt{2}}\bigl(1 - 2c(2q+1)\bigr).
\end{equation}

\section{Joint Time--Frequency 5G-Compliant Optimization of PRS Resources}\label{sec:4_optimization}

In this section, we present a framework for optimizing the time--frequency allocation of \gls{prs} Resources, while guaranteeing full compliance with the 5G NR standard. Building
on the hierarchical \gls{prs} parameterization and ISAC signal model introduced in
the previous section, we explicitly
link the \gls{prs} design vector $\bm{\theta}_{\mathrm{PRS}}$ to the
transmitted waveform and, consequently, to suitable sensing-oriented
metrics.

\subsection{Ambiguity Function of 5G-Compliant PRS Waveforms}\label{sec:IV-A}

We consider the \gls{af} as the fundamental tool for characterizing the performance of waveform design  in terms of  delay--Doppler estimation for multiple targets.
The \gls{af} for \gls{prs}-based sensing was investigated in \cite{5GPRS-BasedSensing-Ambiguity}, showing its favorable auto- and cross-correlation properties  for monostatic sensing. 
However, the impact of the different \gls{prs} allocations and parameter setting under the \gls{mr} scheme was not investigated. 

The \gls{af} $A(\tau, f_d)$ for $x(t;\bm{\theta}_{\mathrm{PRS}})$ is defined as
\begin{equation}\label{eq:ambiguity_function}
    \!A(\tau,f_d;\bm{\theta}_{\mathrm{PRS}})
\!=\!\!
\int_{-\infty}^{\infty}\!\!\!\!\!
x(t;\bm{\theta}_{\mathrm{PRS}})
x^{*}\!(t-\tau;\bm{\theta}_{\mathrm{PRS}})e^{j2\pi f_d t}\,dt
\end{equation}
where $\tau$ and $f_d$ denote the delay and Doppler shift, respectively~\cite{woodward1953probability, Liao2025PulseShaping}. Using the specific parameterization for the OFDM signals  in Sec.~\ref{subsec:3_1_tx_signal} and focusing on the \gls{prs} \gls{re} as per \eqref{eq:x_prs}, the \gls{af} can be  conveniently expressed as~\cite{5GPRS-BasedSensing-Ambiguity, Wang2016Ambiguity}
\begin{align}
&A(\tau,f_d;\bm{\theta}_{\mathrm{PRS}})
=
\sum_{m_1=0}^{M-1}\sum_{m_2=0}^{M-1}
\sum_{k_1=0}^{N-1}\sum_{k_2=0}^{N-1}
[\mathbf X_{\mathrm{PRS}}(\bm{\theta}_{\mathrm{PRS}})]_{k_1,m_1} \nonumber \\
&\qquad\times
[\mathbf X_{\mathrm{PRS}}(\bm{\theta}_{\mathrm{PRS}})]^{*}_{k_2,m_2}
A_I(k_1,k_2,m_1,m_2;\tau,f_d),
\label{eq:prs_af_parametric}
\end{align}
where $A_I(\cdot)$ accounts for the contribution of the OFDM basis
functions associated with both the \gls{cp} and useful symbol parts and is given by (using \eqref{eq:ofdm_basis})
\begin{align}
&A_I(k_1,k_2,m_1,m_2;\tau,f_d)
=
e^{-j2\pi f_{k_1}m_1T_S}
e^{j2\pi f_{k_2}(\tau+m_2T_S)}
\nonumber \\
&\qquad\times
\sum_{g_1\in\{\mathrm{CP},\mathrm{O}\}}
\sum_{g_2\in\{\mathrm{CP},\mathrm{O}\}}
C_{g_1,k_1}C^{*}_{g_2,k_2}
I_{1,2}(\tau,f_d),
\label{eq:AI_definition}
\end{align}
with
\begin{equation}
I_{1,2}(\tau, f_d) = \Delta t_{1,2}\,
\text{sinc}\bigl((\Delta f_k + f_{d})\,\Delta t_{1,2}\bigr)\,
e^{j2\pi(\Delta f_k+f_{d})\,t_{\text{avg}}},
\end{equation}
where $\mathrm{sinc}(x)=\sin(\pi x)/(\pi x)$,  $\Delta t_{1,2} = t_{\text{max}} - t_{\text{min}}$,
$t_{\text{avg}} = (t_{\text{max}} + t_{\text{min}})/2$, $\Delta f_k = f_{k_1} - f_{k_2}$, and $[t_{\text{min}}, t_{\text{max}}]$ is the overlap between the two OFDM basis functions and are given by
\begin{align}
t_{\min}
\!=
&\max
\left\{
m_1T_S+\beta_{g_1},
\,
\tau \!+\! m_2T_S+\beta_{g_2}
\right\}, \\
\!t_{\max}
\!=\!
\min
&\left\{
m_1T_S \!+ \! \beta_{g_1} \!+ \! L_{g_1},
\,
\tau \!+\! m_2T_S \!+\! \beta_{g_2} \!+\! L_{g_2}
\right\}.
\end{align}

\subsection{Waveform Performance Metrics}\label{sec:IV-B}
Different metrics can be derived from the \gls{af} to quantify the sensing properties of a transmitted waveform. In this work, we focus on two complementary  metrics, namely the
\gls{pslr} and the \gls{islr}, which jointly characterize different aspects of target separability in the delay--Doppler domain. Specifically, the \gls{pslr} measures the relative strength of the largest sidelobe with respect to the mainlobe peak and therefore captures the worst-case ambiguity induced by secondary peaks. In contrast, the
\gls{islr} measures the aggregate sidelobe energy relative to that
contained in the mainlobe, thus quantifying the overall energy leakage
outside the desired delay--Doppler  region. Lower values of
both metrics are desirable, since they correspond to reduced masking of weak targets and improved discrimination among closely spaced
scatterers. Given their complementary nature, we jointly exploit
\gls{pslr} and \gls{islr} to construct a suitable cost
function for PRS resource optimization. 

Let \(\Omega_{\mathrm{M}}\) and \(\Omega_{\mathrm{S}}\) denote the mainlobe and sidelobe regions of the \gls{af}, respectively.
We define \(\Omega_{\mathrm{M}}\) as the delay--Doppler region
delimited by the first nulls surrounding the main peak at
\((\tau,f_d)=(0,0)\), whereas \(\Omega_{\mathrm{S}}\) contains the
remaining points of the considered delay--Doppler region of interest,
whose extent is specified in Sec.~\ref{sec:numerical_results}.
For a given PRS configuration \(\bm{\theta}_{\mathrm{PRS}}\), the
\gls{pslr} metric is defined as
\begin{equation}
\mathcal{S}_{\mathrm{PSLR}}
(\bm{\theta}_{\mathrm{PRS}})
=
\frac{
\displaystyle
\max_{(\tau,f_d)\in\Omega_{\mathrm{S}}}
\left|
A(\tau,f_d;\bm{\theta}_{\mathrm{PRS}})
\right|^2
}{
\left|
A(0,0;\bm{\theta}_{\mathrm{PRS}})
\right|^2
},
\label{eq:pslr_metric}
\end{equation}
while the \gls{islr} metric is given by
\begin{equation}
\mathcal{S}_{\mathrm{ISLR}}
(\bm{\theta}_{\mathrm{PRS}})
=
\frac{
\displaystyle
\sum_{(\tau,f_d)\in\Omega_{\mathrm{S}}}
\left|
A(\tau,f_d;\bm{\theta}_{\mathrm{PRS}})
\right|^2
}{
\displaystyle
\sum_{(\tau,f_d)\in\Omega_{\mathrm{M}}}
\left|
A(\tau,f_d;\bm{\theta}_{\mathrm{PRS}})
\right|^2
}.
\label{eq:islr_metric}
\end{equation}

\subsection{Proposed Optimization Framework}\label{sec:IV-C}
Building on the metrics introduced above, we now
reformulate the proposed optimization framework for the design of the
PRS time--frequency allocation. 

\emph{P1: Optimal 5G-Compliant PRS Resource Allocation:} We first consider the problem of determining how the available PRS
resources should be arranged in the time--frequency grid to optimize
their sensing properties. To this end, we combine the complementary
PSLR and ISLR metrics introduced in the previous subsection into the
ambiguity score
\begin{equation}
\mathcal{S}_{\text{amb}}(\bm{\theta}_{\mathrm{PRS}})
=
\mathcal{S}_{\mathrm{PSLR}}(\bm{\theta}_{\mathrm{PRS}})
+
\mathcal{S}_{\mathrm{ISLR}}(\bm{\theta}_{\mathrm{PRS}}).
\label{eq:sensing_score}
\end{equation}
Since lower values of both 
metrics are desirable, minimizing
$\mathcal{S}_{\text{amb}}(\bm{\theta}_{\mathrm{PRS}})$ favors \gls{prs} configurations
that jointly reduce the strongest ambiguity sidelobes and the aggregate
energy outside the mainlobe region.
At the same time, estimation of range and Doppler parameters of the targets is also of concern, hence the waveform design should also take this task into account, namely by considering a parameter estimation score in addition to the ambiguity score \eqref{eq:sensing_score}. In this respect, the \gls{crlb} provides a gold standard for the achievable accuracy in terms of variance of any unbiased estimator of the target range and velocity. Adapting the \glspl{crlb} of an \gls{ofdm} waveform ~\cite{braun2011Crlb, 5GPRS-BasedSensing-Ambiguity,CRLB_OFDM_radar} to a generic $\bm{\theta}_{\mathrm{PRS}}$ configuration, we obtain
\begin{equation}
\mathrm{CRLB}_{r} = \frac{6 (4\pi N_0)\, r^4}{P_{\mathrm{Tx}}G\,  \sigma_{\mathrm{RCS}}}  \cdot \frac{f_\mathrm{carrier}^2 B}{\left(N^2_{\mathrm{PRS}} - 1\right) E_{\mathrm{PRS}}(\bm{\theta}_{\mathrm{PRS}}) \Delta f},
    \label{eq:crlb_r}
\end{equation}
\begin{equation}
    \mathrm{CRLB}_{v} = \frac{6 (4\pi N_0)\, r^4}{P_{\mathrm{Tx}}G\, \sigma_{\mathrm{RCS}}} \cdot \frac{B}{\left(M_\mathrm{PRS}^2 - 1\right) E_{\mathrm{PRS}}(\bm{\theta}_{\mathrm{PRS}}) T_S},
    \label{eq:crlb_v}
\end{equation}
where $P_{\mathrm{Tx}}$, $G$, and $N_0$ denote the total transmit power, the antenna gain, and the noise power at the receiver, respectively; $r$ is the target distance and $\sigma_{\mathrm{RCS}}$ its \gls{rcs}; 
$N_\mathrm{PRS}$ and $M_\mathrm{PRS}$ are the numbers of active subcarriers and symbols of the $\bm{\theta}_\mathrm{PRS}$ configuration.
Both bounds therefore depend on hardware parameters ($P_{\mathrm{Tx}}$, $G$, $N_0$),  target parameters ($r$, $\sigma_{\mathrm{RCS}}$),  numerology parameters ($f_\mathrm{carrier}$, $B$, $\Delta f$, $T_S$), which are assumed fixed during the optimization step, and on the energy of the waveform, which is directly determined by the number of active symbols and subcarriers. Unfortunately, hardware and target parameters are completely unknown at the waveform design stage, therefore they cannot be included in the definition of a parameter estimation score. We thus propose to adopt the energy of each \gls{prs} waveform as a surrogate of the oracle \glspl{crlb}. Indeed, a higher waveform energy improves the coherent processing gain at the receiver, thereby increasing the overall \gls{snr} and reducing both bounds. As demonstrated in \eqref{eq:energy_of_PRS}. $E_{\mathrm{PRS}}(\bm{\theta}_{\mathrm{PRS}})$ only depends on the number of occupied \gls{re}. Hence, increasing the number of occupied \glspl{re} results in a higher transmitted energy and, consequently, in improved parameter estimation, which in turn yields better sensing performance.

The score associated with the energy term is defined as
\begin{equation}\label{eq:energy_score}
\mathcal{S}_{\text{energy}}(\bm{\theta}_{\mathrm{PRS}})
= -E_{\mathrm{PRS}}(\bm{\theta}_{\mathrm{PRS}})
\end{equation}
where the negative sign is introduced because the overall objective function is formulated as a minimization problem. Minimizing $\mathcal{S}_{\text{energy}}$ promotes configurations with a larger number of \glspl{re} and, consequently, a higher transmitted energy.

Putting together the two score functions, the overall cost function $\mathcal{S}(\bm{\theta}_{\mathrm{PRS}})$ is defined as
\begin{equation}\label{eq:score_all}
\mathcal{S}(\bm{\theta}_{\mathrm{PRS}})
=
\lambda \tilde{\mathcal{S}}_{\text{amb}}(\bm{\theta}_{\mathrm{PRS}})
+ (1-\lambda)
\tilde{\mathcal{S}}_{\text{energy}}(\bm{\theta}_{\mathrm{PRS}}),
\end{equation}
where the tilde denotes suitable transformations of the score functions in \eqref{eq:sensing_score} and \eqref{eq:energy_score} (including normalizations and other mappings) to better capture the bi-objective trade-off, and $\lambda\in[0,1]$ controls the relative emphasis placed on either term. 
In the resulting formulation, the transmitted energy and the geometry of the ambiguity function are jointly considered to determine the best \gls{prs} allocation scheme. Problem P1 can be finally restated as follows:
\begin{mini!}|s|
  {\bm{\theta}_{\mathrm{PRS}}}
  {\mathcal{S}(\bm{\theta}_{\mathrm{PRS}})}
  {\label{eq:optimization_problem}}
  {\mathrm{P1}:\quad}
\addConstraint{\max_{j}(n_{\text{start}}^{(j)} + D^{(j)}_{\text{S}}) - \min_{j}(n_{\text{start}}^{(j)}) = D} \label{eq:duration_constraints}
\addConstraint{\max_{j}(k_{\text{PRB}}^{(j)} + N_{\text{PRB}}^{(j)}) - \min_{j}(k_{\text{PRB}}^{(j)}) \!=\! K} \label{eq:bandwidth_constraints}
\addConstraint{\bm{\theta}_{\mathrm{PRS}} \in \mathcal{F}_{\text{3GPP}}} \label{eq:constraint_standard}
\addConstraint{E_{\mathrm{PRS}}(\bm{\theta}_{\mathrm{PRS}}) \leq \rho\, D N^{\text{slot}}_{\text{sym}} K N^{\text{PRB}}_{\text{SC}}} \label{eq:budget_constraints}
\end{mini!}

\noindent for all $j \in \{1,\ldots,N_{\text{RS}}\}$ and $i \in \{1,\ldots,N_R^{(j)}\}$. 

Constraints~\eqref{eq:duration_constraints}-\eqref{eq:bandwidth_constraints} enforce \emph{resolution fairness} (in both Doppler and range domains)
among candidate configurations. In particular, \eqref{eq:duration_constraints} fixes the total waveform duration $D$ (in slots), hence the overall temporal aperture of the PRS waveform, whereas \eqref{eq:bandwidth_constraints} fixes the total bandwidth $K$ (in \glspl{prb}) and in turn its overall frequency aperture.  
$D$ and $K$ characterize the span between the first and last occupied
resources rather than their actual occupancy. Hence, unoccupied slots,
OFDM symbols, or PRBs may occur within the prescribed apertures,
allowing different PRS configurations to exhibit distinct internal
time--frequency geometries while retaining the same nominal resolution.
Here, $n_{\text{start}}^{(j)} = n_{\text{S}}^{(j)} + \min_i(n_{\text{so}}^{(j,i)})$ denotes the actual starting slot of the $j$-th \gls{prs} set, while $D_S^{(j)}$ is the corresponding duration in slots:
\begin{equation}
    D_S^{(j)}\!=\!
    \max_i\left(\!n_{\text{so}}^{(j,i)}\!\right) \!-\! \min_i\left(\!n_{\text{so}}^{(j,i)}\!\right)
    \!+\! \left(\!N_{\text{rep}}^{(j)}-1\!\right)\!N_{\text{gap}}^{(j)} \!+\! 1,
\end{equation}
with $i \in \{1,\ldots,N_R^{(j)}\}$.

Constraint~\eqref{eq:constraint_standard} ensures that the selected configuration complies with the 3GPP specification~\cite{3gpp_38211}, where $\mathcal{F}_{\text{3GPP}}$ incorporates the admissible values and dependencies among the parameters collected in
$\bm{\theta}_{\mathrm{PRS}}$, as defined in
Sec.~\ref{subsec:2_3_prs_def} and summarized in
Table~\ref{tab:prs_parameters}. 
In addition,  the joint constraint $(M^{(j,i)}_{\mathrm{PRS}},K^{(j)}_{\text{comb}}) \in \mathcal{V}$ is included in $\mathcal{F}_{\text{3GPP}}$, where $\mathcal{V}$ collects all valid combinations of $M^{(j,i)}_{\mathrm{PRS}}$ and $K^{(j)}_{\text{comb}}$ given by
\begin{equation*}
    \mathcal{V} =
    \Big\{
    \big(M^{(j,i)}_{\mathrm{PRS}},K^{(j)}_{\text{comb}}\big)
    \Big|
    M^{(j,i)}_{\mathrm{PRS}} = 1
    \lor
    M^{(j,i)}_{\mathrm{PRS}} \,\mathrm{mod}\, K^{(j)}_{\text{comb}}=0
    \Big\}.
\end{equation*}

Finally, constraint~\eqref{eq:budget_constraints} limits the energy budget that can be assigned to PRS transmission. The parameter $\rho$
denotes the fraction of the considered time--frequency region allocated
to the gNB by the scheduler. This fraction
naturally reflects the cooperative partition of the available 
resources among neighboring gNBs operating over the same 
area, whose PRS allocations are kept
orthogonal to avoid resource collisions.

\emph{P2: Minimum Energy PRS Resource Allocation:} By solving P1,  the
optimal configuration $\bm{\theta}^{\star}_{\mathrm{PRS}}$ is
identified. However, one may also consider a further optimization, namely to seek the most energy-efficient configuration with sensing capabilities not deviating too much from $\bm{\theta}^{\star}_{\mathrm{PRS}}$. To this end, the aim of the optimization problem P2 can be restated as minimizing the
transmitted waveform energy (number of allocated
\glspl{re}), subject to a sensing-quality threshold
$\varepsilon$, i.e., 
\begin{mini!}|s|
{\bm{\theta}_{\mathrm{PRS}}} {E_{\mathrm{PRS}}(\bm{\theta}_{\mathrm{PRS}})}{\label{eq:optimization_problem_Energy}}
  {\mathrm{P2}:\quad}
\addConstraint{\max_{j}(n_{\text{start}}^{(j)} + D^{(j)}_{\text{S}}) - \min_{j}(n_{\text{start}}^{(j)}) = D} \label{eq:duration_constraints_Energy}
\addConstraint{\max_{j}(k_{\text{PRB}}^{(j)} + N_{\text{PRB}}^{(j)}) - \min_{j}(k_{\text{PRB}}^{(j)}) \!=\! K} \label{eq:bandwidth_constraints_Energy}
\addConstraint{\bm{\theta}_{\mathrm{PRS}} \in \mathcal{F}_{\text{3GPP}}} \label{eq:constraint_standard_Energy}
\addConstraint{E_{\mathrm{PRS}}(\bm{\theta}_{\mathrm{PRS}}) \leq \rho\, D N^{\text{slot}}_{\text{sym}} K N^{\text{PRB}}_{\text{SC}}} \label{eq:budget_constraints_Energy}
\addConstraint{\mathcal{S}(\bm{\theta}_{\mathrm{PRS}}) \leq \varepsilon} \label{eq:score_constraints_Energy}
\end{mini!}
The first four constraints in P2 are identical to those of P1 and ensure a fair comparison by enforcing the same waveform duration,
bandwidth, 3GPP-compliant configuration space, and energy budget.
Constraint~\eqref{eq:score_constraints_Energy} guarantees that only
configurations achieving a sensing score below the prescribed threshold
$\varepsilon$ are considered, thereby preserving the desired sensing
performance while minimizing the transmitted energy. Notice that the choice of $\varepsilon$ entails a trade-off between  energy saving and sensing performance, compared to the optimal solution $\bm{\theta}^{\star}_{\mathrm{PRS}}$, therefore in practice it should be commensurate with the values of $\mathcal{S}(\bm{\theta}^{\star}_{\mathrm{PRS}})$ and then tuned based on the desired priorities, as will be shown in Sec. \ref{sec:numerical_results}.

\subsection{PRS Resource Allocation Strategies}\label{sec:IV-D}

\begin{figure*}[]
    \centering
    \includegraphics[width=\linewidth]{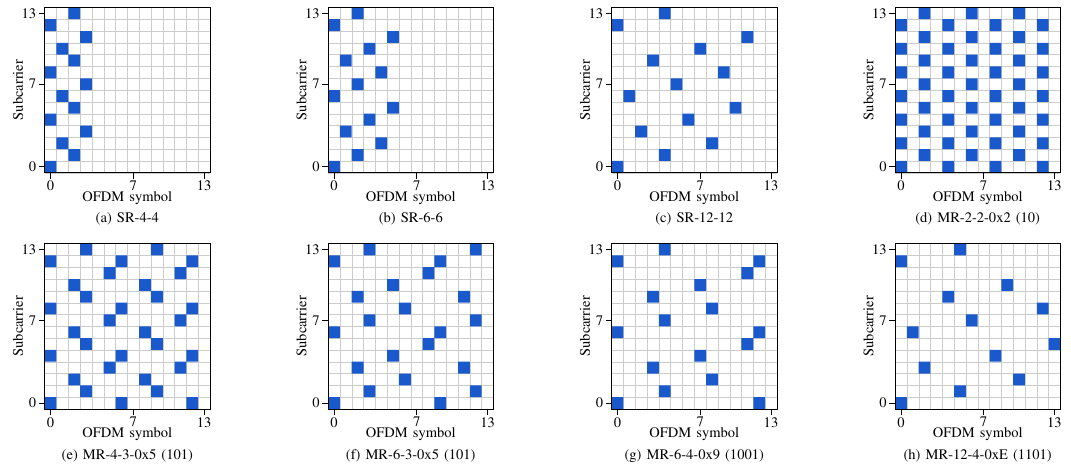}
    \caption{Examples of allocation strategies for both SR and MR cases. SR-$K_\text{comb}$-$M_{\mathrm{PRS}}$ denotes a single-resource configuration with specific values of $K_\text{comb}$ and $M_{\mathrm{PRS}}$, while MR-$K_\text{comb}$-$M_{\text{comb}}$-0xHH denotes a multi-resource scheme with specific values of $K_\text{comb}$ and $M_{\text{comb}}$, together with the corresponding bitmap in hexadecimal format (binary representation in parentheses).}
    \label{fig:allocation_strategies}
\end{figure*}

The optimization problems formulated in the previous subsection involve a large configuration space, making an exhaustive exploration of all possible \gls{prs} configurations computationally prohibitive. To limit the search complexity while preserving the main design trade-offs, we provide in the following suitable reduced-complexity search strategies for both  \gls{sr} and  \gls{mr} configuration.

Since only a single \gls{rs}  is considered, the  index $j$ is omitted in the following notation for simplicity. Moreover, without loss of generality, the slot index of the \gls{prs} set is fixed to zero, i.e., $n_{\mathrm{S}}^{(1)}=n_{\mathrm{S}}=0$, since a time shift of the complete waveform does not affect the resulting \gls{af} nor the considered sensing metrics. Therefore, the available time resources are characterized only by the relative positioning of the individual \gls{prs} resources within the selected duration window.

\textit{Single-Resource Strategy} (\gls{sr}): 
Within the \gls{sr} strategy, all time and frequency offsets, namely
$k_{\text{PRB}}$, $n_{\text{so}}$, $m_{\text{start}}$, and
$k_{\text{SC}}$, are set to zero: since the considered sensing metrics
are invariant to global time and frequency shifts of the transmitted
waveform, the time and frequency origins can be taken without loss of
generality at the first active symbol and at the first active subcarrier
of the allocation, respectively. To obtain the feasible solutions for both P1 and P2, the parameters $N_{\text{gap}}$, $N_{\text{rep}}$, and $N_{\text{PRB}}$ must satisfy the fairness constraints, which in the \gls{sr} case are fulfilled when $(N_{\text{rep}}-1)N_{\text{gap}}=D-1$ and $N_{\text{PRB}}=K$. Note that, since $N_{\text{rep}}$ and $N_{\text{gap}}$ are constrained to
powers of two, the \gls{sr} duration constraint admits a solution only
for specific values of $D$. The \gls{mr} strategy is not subject to this
limitation, as the observation window is spanned by the symbol pattern
rather than by the repetition mechanism. The value of $D$  in
Sec.~\ref{sec:numerical_results} is selected so that both strategies admit
feasible configurations, ensuring a fair comparison. 

\textit{Multi-Resource Strategy} (\gls{mr}): Compared with the \gls{sr} approach, the \gls{mr}
strategy provides increased flexibility by exploiting multiple \gls{prs} resources and
by combining different values of $\bm{\theta}_{\mathrm{set}}$ and
$\bm{\theta}_{\mathrm{R}}^{(i)}$. The proposed idea is to exploit such additional degrees of freedom for waveform design, while still meeting the waveform duration, bandwidth, budget, and 3GPP compliance constraints.
In particular, we fix the duration of each PRS Resource to a single \gls{ofdm} symbol and set the number of Resources
$N_{\mathrm{R}}$ equal to the number of symbols to be allocated by a given
configuration. In this way, we analyze different \gls{mr} configurations, each with a different symbol allocation scheme.  
Accordingly, we let
$M_{\mathrm{PRS}}^{(i)}=N_{\text{rep}}=N_{\text{gap}}=1$, $\forall i$, and
the starting subcarrier $k_{\text{SC}}^{(i)}$ of each resource follows the frequency offset
pattern specified in~\cite[Table~7.4.1.7.3-1]{3gpp_38211} as a function
of $K_{\text{comb}}$, with $i-1$ playing the role of the
symbol index within a \gls{prs} resource. This choice preserves the
comb-like structure across resources, mirroring the frequency-domain
pattern imposed by the 3GPP standard in the \gls{sr} case.

To span all the admissible configurations, we introduce a regular symbol pattern of duration $M_{\text{comb}}$ symbols, described by the bitmap
$\bm{m}_{\text{map}}=\bigl[m_{\text{map}}^{(0)},m_{\text{map}}^{(1)},\dots,
m_{\text{map}}^{(M_{\text{comb}}-1)}\bigr]^{\mathsf{T}}\in\{0,1\}^{M_{\text{comb}}}$, where $m_{\text{map}}^{(\ell)}=1$ marks an active symbol within the pattern and $m_{\text{map}}^{(\ell)}=0$ an empty one, with $\ell\in\{0,\dots,M_{\text{comb}}-1\}$. The case $M_{\text{comb}}=1$ corresponds
to a fully contiguous allocation, in which all the symbols of the $D$-slot
window are occupied. The number of possible bitmaps is therefore equal to $2^{M_{\text{comb}}}$,
which is reduced to $2^{M_{\text{comb}}-1}$ by considering only bitmaps
with the starting bit active.  Moreover, a bitmap of length $M_{\text{comb}}$
is excluded whenever it consists of a shorter block of length
$M'_{\text{comb}} < M_{\text{comb}}$ 
repeated
$M_{\text{comb}}/M_{\text{comb}}'$ times, since such a configuration is already
accounted for when $M_{\text{comb}} = M'_{\text{comb}}$ is considered. For example, the
bitmap $[1,0,1,0]^{\mathsf{T}}$ with $M_{\text{comb}}=4$ is a two-fold
repetition of $[1,0]^{\mathsf{T}}$, and is therefore excluded, being
already covered by the $M_{\text{comb}}=2$ case. 
Finally, the overall allocation is obtained by concatenating
$\lceil DN_{\text{sym}}^{\text{slot}}/M_{\text{comb}}\rceil$ replicas of
the selected bitmap and truncating the result to the observation window;
collecting the indices of its non-zero entries yields the vector of
active symbols $\bm{m}_{\mathrm{a}} \in \mathbb{Z}_{+}^{N_{\mathrm{R}}}$.

Each active symbol is then mapped onto the starting slot and the starting symbol
of the corresponding \gls{prs} resource as
\begin{equation}\label{eq:mr_time_mapping}
    \!\!n_{\text{so}}^{(i)}\!\!=\!\!
    \left\lfloor\! \frac{m_{\mathrm{a}}^{(i)}}{N_{\text{sym}}^{\text{slot}}}
    \!\right\rfloor\!\!,\;
    m_{\text{start}}^{(i)}\!=\!m_{\mathrm{a}}^{(i)}\,\mathrm{mod}\,N_{\text{sym}}^{\text{slot}},\; \forall i\!\in\!\{\!1,\dots,\!N_{\mathrm{R}}\!\}.
\end{equation}

Finally, the bandwidth constraints of both P1 and P2 are met by setting
$N_{\text{PRB}}=K$ and $k_{\text{PRB}} =0$, whereas the
duration constraint is enforced a posteriori on the resulting resource
set. Since $n_{\mathrm{S}}=0$ and
$N_{\text{rep}}=N_{\text{gap}}=1$, it reduces to
$\max_i (n_{\text{so}}^{(i)}) - \min_i (n_{\text{so}}^{(i)}) = D-1$;
only the bitmaps whose active symbols span exactly $D$ slots are
therefore retained. 

Fig.\ref{fig:allocation_strategies} depicts some examples of both allocation strategies, focusing on a single \gls{prs} allocated slot. To ease readability, the following notation is adopted: SR-$K_\text{comb}$-$M_{\mathrm{PRS}}$ denotes a \gls{sr} configuration with specific values of $K_\text{comb}$ and $M_{\mathrm{PRS}}$, while MR-$K_\text{comb}$-$M_{\text{comb}}$-0xHH denotes a \gls{mr} scheme with specific values of $K_\text{comb}$ and $M_{\text{comb}}$, together with the corresponding bitmap expressed with two hexadecimal digits 0xHH.

Thanks to the reduced search spaces obtained via the proposed \gls{sr} and \gls{mr} strategies, both P1 and P2 become computationally feasible; the implementation details and the considered
parameter values are reported in Sec.~\ref{sec:numerical_results}.

\section{Clustering-Enhanced Multi-Target Detection}\label{sec:5_sensing}

We first link the range-Doppler map of
a \gls{prs} waveform to relevant parameters.
We then propose a clustering strategy that exploits the structure of the range-Doppler map to mitigate spurious detections arising from imperfect target cancellation.
\subsection{Range--Doppler Map}\label{sec:RDM_section}
Range and velocity of each target is extracted from the  range--Doppler profile, obtained through the 2-D periodogram $\mathbf{P}$~\cite{Delamou2023AnEfficient,MikkoOFDMradar}. Its $(r,v)$-th element is computed as:
\begin{equation}\label{eq:profile}
[\mathbf{P}]_{r,v} =
\Bigg| \sum_{m=0}^{\tilde{M}-1}
\smashoperator[r]{\sum_{k=0}^{\tilde{N}-1}}
[\mathbf{F}_\mathrm{CH}(\bm{\theta}_{\mathrm{PRS}})]_{k,m}
[\mathbf{W}]_{k,m}
e^{j 2 \pi \frac{k r}{\tilde{N}}}
e^{-j 2 \pi \frac{m v}{\tilde{M}}}
\Bigg|^{2}\!,
\end{equation}
where $[\mathbf{W}]_{k,m}$ denotes the $(k,m)$-th entry of a two-dimensional weighting window, and the indices $r$ and $v$ span the range and velocity bins of the radar image, respectively. The inner summation performs an \gls{ifft} of $\tilde{N} \geq N$ points along the frequency (range) dimension, whereas the outer summation performs an \gls{fft} of $\tilde{M} \geq M$ points along the time (Doppler) dimension, thereby yielding a 2-D delay--Doppler map.

The range and velocity resolutions, denoted by $\Delta r$ and $\Delta v$, mainly depend on the signal bandwidth and on the number of observed \gls{ofdm} symbols, respectively. The latter includes both active symbols and inactive symbols occurring between active symbols. They are given by:
\begin{equation}
\Delta r = \frac{c}{2B}, \qquad
\Delta v = \frac{c}{2 M T_{\mathrm{S}} f_{\text{carrier}}}.
\end{equation}
Then each cell $(r,v)$ corresponds to a specific range and velocity by $r_{\text{dist}} = cr/(2 \tilde{N} \Delta f)$ and $v_{\text{speed}} = cv/(2 \tilde{M} T_\text{S} f_\text{carrier})$.
The unambiguous range and velocity, denoted by $r_{\text{unamb}}$ and $v_{\text{unamb}}$, must also be carefully considered when $\mathbf{F}_\text{CH}$ exhibits periodic structures in both the frequency and time domains. Such structures can give rise to ghost targets, i.e., sidelobes generated by actual targets that may be indistinguishable from the corresponding true targets, potentially resulting in false alarms. According to the \gls{prs} structure formalized in Sec. \ref{subsec:2_3_prs_def}, the parameter governing the unambiguous range in the frequency domain is $K_{\text{comb}}$, whereas the corresponding parameter in the time domain is $M_{\text{comb}}$ introduced in Sec.~\ref{sec:IV-D}, whose value depends on the specific \gls{prs} configuration. Accordingly, the unambiguous range and velocity are given by:
\begin{equation}\label{eq:unambiguos_r_v}
r_{\text{unamb}} = \frac{c}{2\Delta f K_{\text{comb}}}, \qquad
v_{\text{unamb}} = \frac{c}{2 T_{\mathrm{S}} f_{\text{carrier}} M_{\text{comb}}}
\end{equation}
and to avoid ghost targets, the maximum detectable range $r_{\text{max}}$ and velocity  $v_{\text{max}}$ must satisfy
\begin{equation}\label{eq:limits_delay_doppler}
r_{\text{max}} < r_{\text{unamb}}, \qquad
2\cdot v_{\text{max}} < v_{\text{unamb}}.
\end{equation}
For \gls{ofdm}-based sensing,  $r_{\text{max}} = \frac{c T_{\text{CP}}}{2}$ ($\tau_{\text{max}} = T_{\text{CP}}$) and  $v_{\text{max}} = \frac{c \Delta f}{20f_{\text{carrier}}}$($f^{\text{max}}_d = \frac{\Delta f}{10}$) \cite{MikkoOFDMradar}. Substituting into \eqref{eq:limits_delay_doppler} we can retrieve the feasible values of $K_{\text{comb}}$ and $M_{\text{comb}}$:
\begin{equation}{\label{eq:comb_limits}}
    K_{\text{comb}} < \frac{1}{\Delta f T_{\text{CP}}}, \qquad M_{\text{comb}} < \frac{5}{\Delta f T_{S}}.
\end{equation}

\subsection{Multi-Target Detection Algorithm}\label{sec:multi_detect}
In order to determine whether a \gls{cut} $(r,v)$ of $\mathbf{P}$ is a target ($H_1$  hypothesis) or not ($H_0$  hypothesis),  the detection statistic is tested against a  threshold $\eta$, i.e.,
\begin{equation}
    [\mathbf{P}]_{r,v} \overset{H_1}{\underset{H_0}{\gtrless}} \eta. 
\end{equation}
 The $P_{\text{fa}}$ over the entire $\mathbf{P}$ is
$\label{eq:pfa}
    P_{\text{fa}} = 1 - (1 - P^{\text{CUT}}_{\text{fa}})^{NM}
$
where $P^{\text{CUT}}_{\text{fa}}$ denotes the probability of false alarm of a single \gls{cut}
\begin{equation}\label{eq:pfa_cut}
    P_{\text{fa}}^{\text{CUT}} = P(z > \eta \mid H_0) = 1 - P(z \leq \eta \mid H_0) = 1 - F_z(\eta)
\end{equation}
where $F_z(\eta)$ denotes the \gls{cdf} of the random variable $z$ representing the noise in $\mathbf{P}$. The formula for setting the threshold that guarantees a chosen $P_{\text{fa}}$ is thus obtained as 
\begin{equation}
    \eta = F_z^{-1}\!\left((1 - P_{\text{fa}})^{\frac{1}{NM}}\right).
\end{equation}
The inverse CDF $F_z^{-1}$, if not available analytically, can be estimated empirically from $\mathbf{P}$; the latter approach is more robust in real-world scenarios, such as those   in Sec. \ref{sec:exp}.

In a single-target scenario, the target can be detected by simply taking the maximum value of $\mathbf{P}$: if it exceeds the threshold $\eta$, the corresponding $r$ and $v$ become the range and Doppler estimates of the target, namely
\begin{equation}
(\hat{r},\hat{v})=\operatorname{argmax}_{r,v}\,[\mathbf{P}]_{r,v}
\end{equation}
In a multi-target scenario, however, there may be multiple peaks inside $\mathbf{P}$, each belonging to a different target. Taking only the maximum is no longer sufficient. To this end, we adopt the \gls{sct} algorithm proposed in~\cite{Braun2021Spectral}. 
Despite its simplicity, a key drawback of this approach is the residual caused by the imperfect subtraction between the synthesized periodogram and the real target peak~\cite{DownlinkISAC_Carbonara,braun,Braun2021Spectral}. This residual may lead to multiple detections for a single target, thereby producing false alarms. To mitigate this effect, in the following we propose a clustering stage to group multiple detections into a single peak.

\subsection{Proposed Clustering for Mitigation of Spurious Detections}\label{sec:cluster}
As anticipated, the multi-target detection algorithm yields a list
of candidate raw detections that must be further processed to discard
those belonging to the same lobe of the range--velocity map, as they
likely identify the same physical target. 
Building upon~\cite{DownlinkISAC_Carbonara}, we formalize the proposed clustering  as follows.
Let
$\mathcal{D} = \{(\hat{r}_p,\, \hat{v}_p,\, I_p)\}_{p=1}^{\hat{N}_{\text{scat}}}$
be the set of $\hat{N}_{\text{scat}}$ detected points, with $\hat{r}_p$
 the estimated range, $\hat{v}_p$  the estimated relative
velocity, and $I_p = [\mathbf{P}]_{\hat{r}_p, \hat{v}_p}$  the
corresponding amplitude.

\begin{figure}
    \centering
    \includegraphics[width=0.98\linewidth]{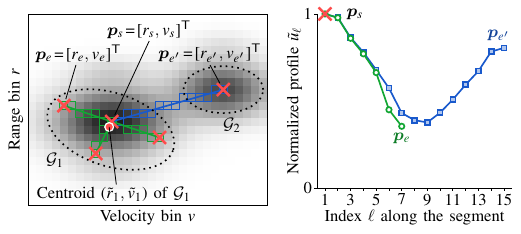}
    \caption{Geometrical description of the proposed clustering strategy.}
    \label{fig:score_re_regular}
\end{figure}

To group detections belonging to the same physical target, we propose a
clustering strategy that exploits the structure of the range--velocity
map. The procedure starts by selecting the detection with the highest
amplitude as the reference point $\bm{p}_s = [r_s, v_s]^\mathsf{T}$. For each remaining
candidate $\bm{p}_e = [r_e, v_e]^\mathsf{T}$, a profile vector $\mathbf{u}$ is extracted
by selecting entries of $\mathbf{P}$ belonging to the segment that connects $\bm{p}_s$ to $\bm{p}_e$
using Bresenham's line algorithm~\cite{Bresenham1965Algorith}, as depicted in Fig. \ref{fig:score_re_regular}. The profile is then normalized by its
peak value, $\tilde{\mathbf{u}} = \mathbf{u}/\max(\mathbf{u})$, and the
candidate $\bm{p}_e$ is assigned to the same cluster as $\bm{p}_s$ if the
normalized profile exhibits a monotonically non-increasing trend from
$\bm{p}_s$ to $\bm{p}_e$, i.e.,
\begin{equation}
    \tilde{u}_{\ell+1} - \tilde{u}_\ell \leq 0,
    \qquad \forall\, \ell = 1, \ldots, L-1,
    \label{eq:monotone_crit}
\end{equation}
where $L$ is the number of points along the segment. All candidates satisfying
\eqref{eq:monotone_crit} are grouped with $\bm{p}_s$ and removed from the
list; the process is then repeated on the remaining detections until all
points have been assigned to a cluster.
 Denoting by $N_C$ the resulting number of clusters and by $\mathcal{G}_n$ the set of the indices belonging to the $n$th cluster, 
the centroid of each cluster
$ \{(r_p, v_p, I_p)\}_{p \in \mathcal{G}_n}$, $n=1,\ldots,N_C$,
is computed as an amplitude-weighted mean of its members:
\begin{equation}
    \tilde{r}_n =
        \frac{\sum_{p \in \mathcal{G}_n} I_p\, r_p}
             {\sum_{p \in \mathcal{G}_n} I_p},
    \qquad
    \tilde{v}_n =
        \frac{\sum_{p \in \mathcal{G}_n} I_p\, v_p}
             {\sum_{p \in \mathcal{G}_n} I_p},
    \label{eq:centroid_weighted}
\end{equation}
The final centroids 
$\mathcal{C} = \{(\tilde{r}_n,\, \tilde{v}_n)\}_{n=1}^{N_C}$ characterize the estimated
range and relative velocity of the $N_C$ detected targets.

\section{Numerical Results}\label{sec:numerical_results}
In this section, we present the numerical results obtained with the proposed optimization framework. First, we describe the resolution of problem P1 and its intriguing bi-objective formulation, by also visualizing its Pareto front. 
Subsequently, we assess the effectiveness of different \gls{prs} allocations in a practical sensing scenario, quantifying both the estimation performance in terms of \gls{rmse} of range and velocity, and the detection capabilities in terms of F1 score. Finally, we present the results of P2 and analyze the trade-off between energy savings and sensing performance.

\subsection{Reference Scenario} 
For both P1 and P2, the bandwidth constraints \eqref{eq:bandwidth_constraints} and \eqref{eq:bandwidth_constraints_Energy} are fixed by selecting $K=272$, which corresponds to the maximum \gls{prs} bandwidth, expressed in \glspl{prb}, allowed by the standard~\cite{3gpp_38211}. Similarly, the duration constraints \eqref{eq:duration_constraints} and \eqref{eq:duration_constraints_Energy} are set to $D=8$ allocated slots, representing a realistic \gls{tdd} configuration for downlink.
Considering a subcarrier spacing of $\Delta f = \SI{30}{kHz}$ (i.e., $\mu = 1$), this structure maps to a \gls{prs} waveform spanning $\sim\!\SI{98}{MHz}$ and lasting \SI{4}{ms}.
Moreover, recalling the 5G resource grid described in Sec.~\ref{sec::2a}, the available \glspl{re} are 365568. 
We set the resource budget parameter of \eqref{eq:budget_constraints} and \eqref{eq:budget_constraints_Energy} to $\rho = 0.2$, meaning that only configurations occupying at most $20\%$ of the available \glspl{re} are considered feasible. 
This choice allows at least five base stations to share the same time--frequency region with non-overlapping \gls{prs} allocations, provided that their patterns are arranged orthogonally (e.g., through different comb offsets). 
All the simulations are conducted by generating signals with a sampling frequency $f_s = \SI{122.88}{MHz}$, i.e., a typical value used in 5G  hardware. 

Finally, for the computation of $\mathcal{S}_{\mathrm{amb}}(\bm{\theta}_{\mathrm{PRS}})$, both the \gls{islr} and the \gls{pslr} are evaluated over  the feasible sensing region derived in Sec.~\ref{sec:RDM_section}, namely $-\tau_{\mathrm{max}} \leq \tau \leq \tau_{\mathrm{max}}$ and $-2f_d^{\mathrm{max}} \leq f_d \leq 2f_d^{\mathrm{max}}$.

\begin{figure*}[t]
    \centering
    \includegraphics[width=0.98\linewidth]{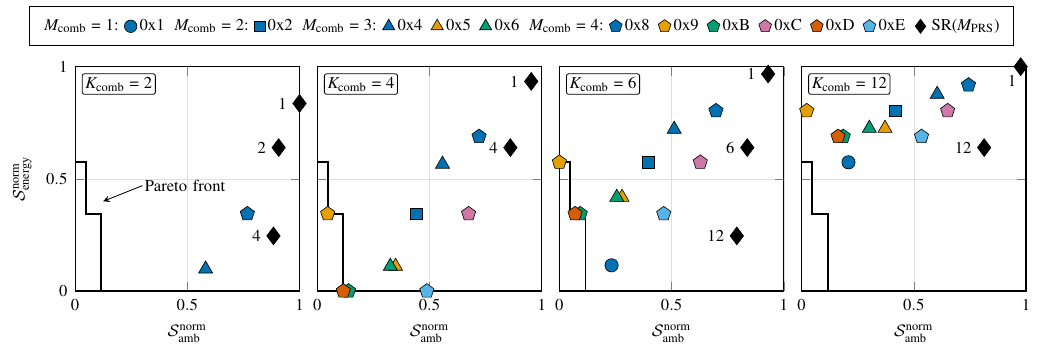}
        \caption{Bi-objective scatter plots of the \gls{prs} configurations in $\Omega_{\mathrm{P1}}$, grouped by $K_{\mathrm{comb}}$. For \gls{mr} configurations, marker shape and color identify $M_{\mathrm{comb}}$ and the temporal allocation bitmap, respectively. \gls{sr} configurations are
labeled by $M_{\mathrm{PRS}}$. The global Pareto front
is also reported in each panel.
    }
    \label{fig:pareto_scatter_detection_energy}
\end{figure*}

\subsection{Analysis of the PRS Allocation Resulting from P1}

We consider as benchmark the \gls{sr} allocation strategy, which under the considered scenario parameters  uniquely implies the feasible values $N_{\mathrm{rep}}=8$, $N_{\mathrm{gap}}=1$, and $N_{\mathrm{PRB}}=272$.
Consequently, the only design parameters that can still be optimized for the \gls{sr} are $K_{\mathrm{comb}}$ and $M_{\mathrm{PRS}}$. 
As to the proposed \gls{mr} allocation strategy, by substituting the above parameter values into~\eqref{eq:comb_limits}, the set of \gls{prs} arrangements further narrows to configurations featuring $M_{\mathrm{comb}} \leq 4$.
The set $\Omega_{\mathrm{P1}}$ comprises all the \gls{sr} and \gls{mr} configuration parameters $\bm{\theta}_{\mathrm{PRS}}$ that satisfy the constraints of P1.
To make $\mathcal{S}_{\mathrm{amb}}(\bm{\theta}_{\mathrm{PRS}})$ and $\mathcal{S}_{\mathrm{energy}}(\bm{\theta}_{\mathrm{PRS}})$ comparable, both are mapped to the interval $[0,1]$ 
through min--max normalization over $\Omega_{\mathrm{P1}}$.
Specifically, $\mathcal{S}_{\mathrm{amb}}(\bm{\theta}_{\mathrm{PRS}})$ is normalized considering the ranking of each configuration when sorted in ascending order (i.e., the configuration with the lowest value of $\mathcal{S}_{\mathrm{amb}}(\bm{\theta}_{\mathrm{PRS}})$ is ranked first and mapped to 0), thus uniformly distributing the range of $\mathcal{S}_{\mathrm{amb}}(\bm{\theta}_{\mathrm{PRS}})$.
The values of ambiguity and energy score normalized over $\Omega_{\mathrm{P1}}$ are defined as $\mathcal{S}^{\mathrm{norm}}_{\mathrm{amb}}(\bm{\theta}_{\mathrm{PRS}})$ and $\mathcal{S}^{\mathrm{norm}}_{\mathrm{energy}}(\bm{\theta}_{\mathrm{PRS}})$, respectively.

Since P1 is characterized by a bi-objective function, we  evaluate $\mathcal{S}^{\mathrm{norm}}_{\mathrm{amb}}(\bm{\theta}_{\mathrm{PRS}})$ and $\mathcal{S}^{\mathrm{norm}}_{\mathrm{energy}}(\bm{\theta}_{\mathrm{PRS}})$ on  two-dimensional plots to understand how these two terms behave.
Results for both SR and MR configurations are shown in Fig.~\ref{fig:pareto_scatter_detection_energy}, for all the possible values of $K_\mathrm{comb}$. The ideal operating point is the origin, corresponding to a \gls{prs} waveform
that simultaneously achieves the best ambiguity properties and the largest available sensing energy. Conversely, moving rightward indicates
a degradation of the ambiguity response, whereas moving upward reflects a reduction of the transmitted PRS energy and, through its inverse
scaling in the \glspl{crlb}, a potentially poorer delay--Doppler estimation accuracy. The non-dominated configurations linked by a solid (black) curve define the Pareto front and represent  allocations for which neither objective can be improved without degrading the other. 

Several observations from Fig.~\ref{fig:pareto_scatter_detection_energy} are now in order.

The additional time--frequency degrees of freedom introduced by the proposed \gls{mr} construction lead to markedly more favorable
operating points than the \gls{sr} benchmark. In particular, for each $K_{\mathrm{comb}}$, the best \gls{mr} configurations attain a lower
normalized ambiguity score than the corresponding \gls{sr} configurations, while several of them simultaneously retain a comparable or larger energy budget. This confirms that independently shifting multiple \gls{prs} resources in time and frequency can substantially reshape the ambiguity response without necessarily sacrificing energy. 

The behavior observed for $K_{\mathrm{comb}}=2$ (first panel) is interesting: although this value provides the densest frequency-domain allocation and
would therefore appear favorable from an energy perspective, the
resource-budget constraint severely limits the admissible temporal
occupancy. As a result, only highly sparse \gls{mr} time patterns, such
as 0x4 and 0x8, remain feasible. Their pronounced temporal periodicity
induces unfavorable Doppler-domain ambiguity structures, losing the
benefit of the denser frequency allocation. 

The opposite behavior is observed for $K_{\mathrm{comb}}=12$ (last panel). The sparse frequency-domain comb substantially reduces the number of active REs and therefore the available sensing energy, causing all configurations to populate the upper portion of the bi-objective planes in Fig.~\ref{fig:pareto_scatter_detection_energy}.
Nevertheless, several of these allocations retain favorable ambiguity
properties and appear toward the left-hand side of the plot. Hence,
large $K_{\mathrm{comb}}$ values can provide good target-separation
properties, but only at the expense of a lower energy budget and, consequently, a less favorable estimation accuracy. 

The most balanced behavior is obtained for the intermediate values
$K_{\mathrm{comb}}=4$ (second panel) and $K_{\mathrm{comb}}=6$ (third panel). Their \gls{mr} configurations include several operating points close to the lower-left
region of the bi-objective plane, revealing a favorable compromise between ambiguity suppression and sensing energy. Importantly, this
region also contains most of the globally non-dominated configurations, showing that the best trade-offs cannot be obtained by maximizing either time- or frequency-domain occupancy alone, but rather require a joint
design of the two allocation dimensions.

Based on this analysis, we identify the optimal solution of P1 as the one with minimum Euclidean distance from the ideal point (origin), i.e.,
\begin{equation}
\mathcal{S}(\bm{\theta}_{\mathrm{PRS}}) = \sqrt{(\mathcal{S}^{\mathrm{norm}}_{\mathrm{amb}}(\bm{\theta}_{\mathrm{PRS}}))^2 + (\mathcal{S}^{\mathrm{norm}}_{\mathrm{energy}}(\bm{\theta}_{\mathrm{PRS}}))^2},\label{eq:score_Euclid}
\end{equation}
which is (up to irrelevant monotonic transformations) in the form \eqref{eq:score_all} since a balanced weighting (i.e., $\lambda = 0.5$) is considered in the following.

\begin{figure}[]
    \centering 
    \includegraphics[width=\linewidth]{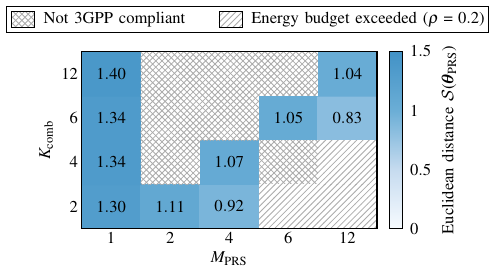}
    \caption{
    Combined sensing score $\mathcal{S}(\bm{\theta}_{\mathrm{PRS}})$
for \gls{sr} configurations as a function of $K_{\mathrm{comb}}$ and $M_{\mathrm{PRS}}$, with infeasible configurations identified by hatched cells.}
    \label{fig:score_re_SR}
\end{figure}

\begin{figure*}[]
    \centering
    \includegraphics[width=\linewidth]{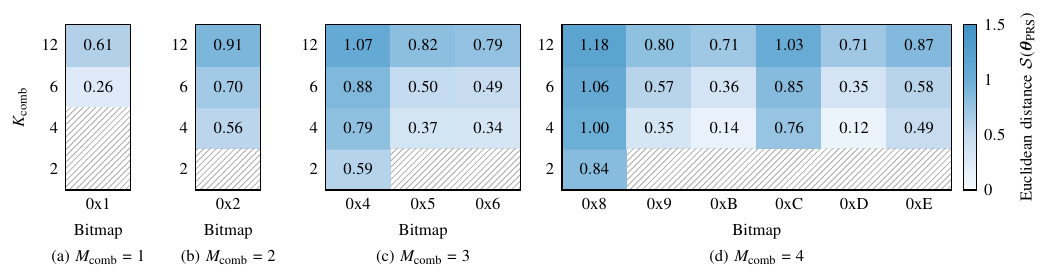}
    \caption{Combined sensing score $\mathcal{S}(\bm{\theta}_{\mathrm{PRS}})$ for \gls{mr} configurations as a function of $K_{\mathrm{comb}}$
and the temporal allocation bitmap, grouped by $M_{\mathrm{comb}}$.
Hatched cells indicate configurations exceeding the energy budget.}
    \label{fig:score_re_MR}
\end{figure*}

The joint score \eqref{eq:score_Euclid} is depicted as a heatmap for both \gls{mr} and \gls{sr} in Figs. \ref{fig:score_re_SR} and \ref{fig:score_re_MR}, respectively. We recall that lower values of $\mathcal{S}(\bm{\theta}_{\mathrm{PRS}})$
correspond to a more favorable compromise between ambiguity properties and sensing energy. Hatched boxes identify configurations that are
excluded either because they violate the 3GPP constraints or exceed the resource budget.

For the \gls{sr} strategy in Fig.~\ref{fig:score_re_SR}, decreasing $M_{\mathrm{PRS}}$ generally degrades both components of the joint criterion. On the one hand, fewer active PRS symbols reduce the transmitted sensing energy. On the other hand, the resulting temporal allocation exhibits stronger periodicity, which gives rise to more pronounced ambiguity sidelobes and consequently worsens both \gls{pslr} and \gls{islr}. For a given $M_{\mathrm{PRS}}$, smaller values of $K_{\mathrm{comb}}$ are generally beneficial because they
increase the frequency-domain PRS density and, hence, the number of active \glspl{re}. Nevertheless, the resource budget and standard-compliance constraints considerably restrict the admissible combinations of $K_{\mathrm{comb}}$ and $M_{\mathrm{PRS}}$. Among the feasible \gls{sr} configurations, the minimum $\mathcal{S}(\bm{\theta}_{\mathrm{PRS}})$ is attained for
$K_{\mathrm{comb}}=6$ and $M_{\mathrm{PRS}}=12$. This configuration, denoted as \emph{SR-6-12}, is therefore used as the benchmark hereafter.

The results for the proposed \gls{mr} strategy are shown in
Fig.~\ref{fig:score_re_MR}. Also in this case, reducing
$K_{\mathrm{comb}}$ generally improves the energy component of the score by increasing the frequency occupancy. The additional
degrees of freedom introduced by the bitmap, however, make the overall behavior considerably richer than in the \gls{sr} case. In particular, for $M_{\mathrm{comb}}=3$ and $M_{\mathrm{comb}}=4$, patterns containing a single active symbol per period, such as 0x4 and 0x8 (in (c) and (d)), yield comparatively large joint scores despite their favorable ambiguity structure. This behavior is mainly due to their low
energy, which strongly penalizes the estimation
component of the objective. The temporal placement of the active symbols also plays a relevant
role among configurations having the same resource occupancy. For example, the 0xC pattern (in (d)), corresponding to the bitmap $[1,1,0,0]$, performs noticeably worse than other patterns with two active symbols such as 0x9. Although the two configurations use the same number of active symbols, 0xC concentrates them at the beginning of each period, whereas 0x9 distributes them over a wider temporal extent. The latter provides a more favorable temporal geometry and consequently a better ambiguity response. This result highlights that the proposed optimization is not merely driven by the
number of allocated \glspl{re}, but also by their allocation within the time--frequency grid.

A particularly relevant outcome of Figs.~\ref{fig:score_re_SR}
and~\ref{fig:score_re_MR} is that a large fraction of the proposed \gls{mr} configurations attain a substantially smaller joint score than the best \gls{sr} benchmark. This advantage stems from the  flexibility of the \gls{mr} allocation. In the \gls{sr} strategy, the
standard comb pattern is periodically repeated over the OFDM symbol structure, which may introduce  replicas in the delay--Doppler domain and thereby increase both \gls{pslr} and \gls{islr}. By contrast, the proposed \gls{mr} allocation decouples the temporal placement of the individual PRS resources, allowing the periodicity of the resulting waveform to be shaped while retaining full 3GPP compliance. As a consequence,
favorable ambiguity properties can be preserved even when the number of active REs is reduced. We anticipate that this property will be exploited in the energy minimization problem P2.

To quantify this gain, Table~\ref{tab:top5_score} compares the five best \gls{mr} configurations against the \emph{SR-6-12} benchmark in terms of the raw ambiguity score
$\mathcal{S}_{\mathrm{amb}}(\bm{\theta}_{\mathrm{PRS}})$, the PRS energy $E_{\mathrm{PRS}}(\bm{\theta}_{\mathrm{PRS}})$,
and the resulting joint score $\mathcal{S}(\bm{\theta}_{\mathrm{PRS}})$. The comparison confirms
that the ranking is not dictated by either objective alone. For instance, \emph{MR-4-4-0xB} achieves the lowest ambiguity score among the reported configurations, but its smaller energy footprint leads to a joint score of $0.35$. Conversely, the \emph{SR-6-12} benchmark provides more sensing energy than \emph{MR-4-4-0xB}, but its markedly poorer ambiguity characteristics result in a substantially larger overall score. The best solution of P1 is 
\emph{MR-4-4-0xD}: its ambiguity score is close to the best value observed over the considered set, while its energy is among the largest allowed by the budget. Accordingly, \emph{MR-4-4-0xD} provides the most favorable overall trade-off between target detection and parameter estimation.

\begin{table}[]
  \centering
  \caption{Top five configurations compared with the \gls{sr} benchmark in terms of $\mathcal{S}_{\mathrm{amb}}(\bm{\theta}_{\mathrm{PRS}})$, $E_{\mathrm{PRS}}(\bm{\theta}_{\mathrm{PRS}})$, and $\mathcal{S}(\bm{\theta}_{\mathrm{PRS}})$.}
  \label{tab:top5_score}
  \footnotesize
  \begin{tabular}{@{}lrcc@{}}
\toprule
Configuration  & $\mathcal{S}_\mathrm{amb}(\bm{\theta}_{\mathrm{PRS}})$ & $ E_{\mathrm{PRS}}(\bm{\theta}_{\mathrm{PRS}})$& $\mathcal{S}(\bm{\theta}_{\mathrm{PRS}})$ \\
\midrule
SR-6-12 (Benchmark) & 0.31 & 52224 & 0.83 \\
\midrule
MR-4-4-0xD & 0.1783 & 68544 & 0.12 \\
MR-4-4-0xE & 0.1784 & 68544 & 0.13 \\
MR-6-1-0x1 & 0.1803 & 60928 & 0.26 \\
MR-4-3-0xB & 0.1818 & 61200 & 0.34 \\
MR-4-4-0xB & 0.1754 & 45696 & 0.35 \\

\bottomrule
\end{tabular}
\end{table}

\begin{figure*}[]
    \centering
    \includegraphics[width=0.98\linewidth]{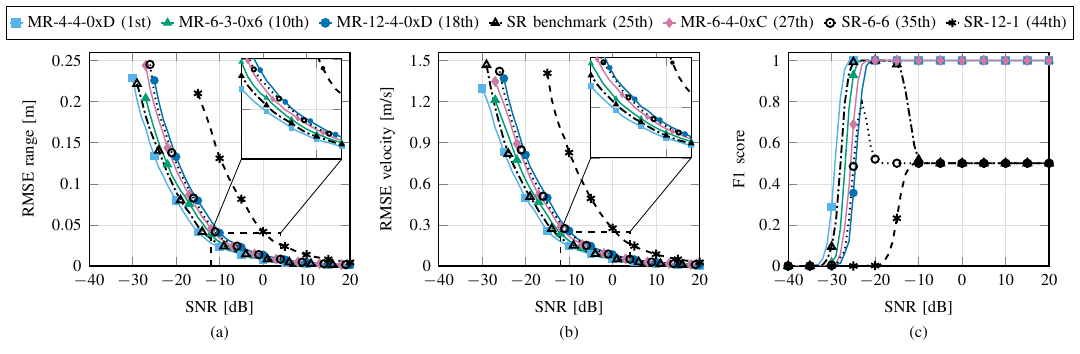}
    \vspace{-6mm}
    \caption{Estimation and detection performance versus SNR for selected \gls{mr} and \gls{sr} configurations: (a) range RMSE, (b) velocity RMSE, and (c) F1 score. The legend indicates the rank of each configuration according to $\mathcal{S}(\bm{\theta}_{\mathrm{PRS}})$. The \gls{sr} benchmark corresponds to SR-6-12.}
    \label{fig:snr_score_re_metrics}
\end{figure*}

\subsection{PRS-Based Target Detection and Estimation}\label{sec:single_target}
The optimization conducted for P1 provides a ranking of the feasible PRS waveforms according to the joint criterion
$\mathcal{S}(\bm{\theta}_{\mathrm{PRS}})$. In this subsection, we assess the  estimation and detection performance resulting from such optimization. 

We consider a single target located at a distance of
about \SI{100}{m} from the gNB and moving with a relative radial velocity of roughly \SI{25}{m/s}.
The carrier frequency is
$f_{\mathrm{carrier}}=\SI{3.95}{GHz}$, while the receiver noise is modeled as \gls{awgn}. The overall received \gls{snr} is varied over the interval $\text{SNR}\in[\SI{-40}{dB},\SI{20}{dB}]$ with a \SI{1}{dB} step. For each SNR value, the reported metrics are averaged over $10^3$ independent Monte Carlo realizations.
We compare several configurations spanning the whole ranking resulting from the P1 optimization, specifically the 1st, 10th, 18th, 27th, 35th, and 44th (i.e., the last one), plus the benchmark strategy SR-6-12 (i.e., the 25th). The corresponding rank is reported in the legend of
Fig.~\ref{fig:snr_score_re_metrics}. The range--Doppler processing in~\eqref{eq:profile} employs a
two-dimensional Blackman--Harris window, applied along both dimensions.
 Detection is performed according to the algorithm described in Sec.~\ref{sec:multi_detect}. Since the simulated noise is \gls{awgn}, and its CDF is therefore known, the detection threshold is computed, for simplicity, according to~\cite[Sec.~3.3.6]{braun} with $P_{\mathrm{fa}} = 10^{-5}$, using the range bins between $r_{\mathrm{max}}$ and $r_{\mathrm{unamb}}$ as noise-only cells.
The proposed clustering procedure of Sec.~\ref{sec:cluster} is also applied; its specific impact on multi-target operation will be investigated in more detail in Sec.~\ref{sec:exp}.

Fig.~\ref{fig:snr_score_re_metrics} reports the \gls{rmse} of the range and relative velocity estimates, and the F1 score, for the seven configurations under analysis. 
As can be noticed from the RMSE on the range (a) and velocity (b), each configuration shows a similar trend, which  mainly depends on the energy of the \gls{prs} resource grid, i.e., allocation strategies with more \glspl{re} benefit from a larger coherent processing gain and therefore achieve a lower \gls{rmse}.
Looking at the range, for instance, the best configuration from P1, MR-4-4-0xD, attains a centimeter-level
RMSE at about $\SI{-22}{dB}$ while using an energy of $E_{\mathrm{PRS}}=68544$.
The SR-12-1 configuration, on the other hand, uses only $E_\mathrm{PRS} = 2176$ but requires about $\SI{-8}{dB}$ to reach comparable accuracy.

It is worth noticing that, among the configurations analyzed here, the SR benchmark would be the second best choice for problem P1.
From a detection perspective, however, we obtain markedly different behaviors. Most of the proposed \gls{mr} configurations undergo a sharp transition from missed
detections to F1 $\approx 1$ and retain nearly perfect detection
performance as the SNR further increases (see (c)). The \gls{sr} configurations, instead, expose the limitations of optimizing sensing energy alone. In particular, the \emph{SR-6-12} benchmark reaches F1 $\approx 1$ at about $\SI{-27}{dB}$, but its performance degrades to approximately $0.5$ at larger SNR values. Such a non-monotonic behavior cannot be attributed to insufficient received energy; rather, increasing SNR progressively exposes sidelobes and ambiguity replicas of the waveform, which exceed the detection threshold and generate spurious target declarations. 
In conclusion, the results confirm that the optimal PRS configuration obtained by the proposed methodology (MR-4-4-0xD) offers the best estimation and detection performance trade-off under the 5G-compliance constraints. 
\vspace{-2mm}
\subsection{Analysis of the Reduced-Energy PRS Allocation Resulting from P2}
While the objective of P1 is to achieve the best sensing performance, for which the energy of the \gls{prs} waveform is a key factor, 
problem P2  aims at minimizing energy consumption and active \glspl{re}, with a controlled degradation of the sensing capabilities. 
Since the constraints partially shared with P1, the set of feasible allocation strategies is  $\Omega_\mathrm{P2}(\varepsilon)\subseteq\Omega_\mathrm{P1}$. 
In particular, $\varepsilon$ controls the fraction of feasible
configurations retained according to their joint sensing score
$\mathcal{S}(\bm{\theta}_{\mathrm{PRS}})$: only configurations
belonging to the best $\varepsilon$-th percentile are admitted in P2. Accordingly, smaller values of $\varepsilon$ impose a more stringent sensing requirement, whereas increasing $\varepsilon$ enlarges the feasible set and provides P2 with greater freedom to reduce the number of active REs. For $\varepsilon=100$, $\Omega_{\mathrm{P2}}(100)=\Omega_{\mathrm{P1}}$, and the sensing score
constraint is therefore effectively inactive.

\begin{figure}[]
    \centering
    \includegraphics[width=\linewidth]{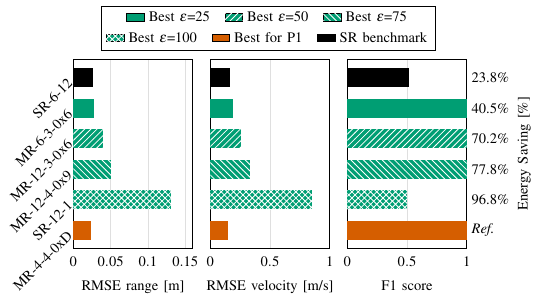}
    \caption{Estimation and detection performance at SNR = \SI{-10}{dB}, considering the optimal P2 solution. For each percentile threshold $\varepsilon$, the minimum-energy feasible PRS configuration is reported in terms of
range RMSE, velocity RMSE, and F1 score. The best P1 allocation and the SR benchmark are included for reference. Percentages on the right-hand side denote the energy saving relative to the P1 solution.}
    \label{fig:barplot_snr_P2}
\end{figure}

We investigate $\varepsilon\in\{25,50,75,100\}$ and evaluate the resulting performance in terms of range and velocity RMSE and F1 detection score. Fig.~\ref{fig:barplot_snr_P2} reports the results at $\mathrm{SNR}=-10$~dB for the minimum-energy configuration selected by P2 at each value of $\varepsilon$. The best P1 allocation \emph{MR-4-4-0xD} is also included as the sensing-performance reference, whereas \emph{SR-6-12} represents the conventional SR benchmark. The energy-saving percentages reported on the right-hand side are computed
with respect to the P1 solution.

A clear trade-off emerges as the sensing-score constraint is relaxed. For $\varepsilon=25$, P2 selects \emph{MR-6-3-0x6}, which reduces the transmitted PRS energy by $40.5\%$ while preserving essentially the same range/velocity estimation accuracy and an F1 score equal to one. This operating point is particularly relevant because the energy reduction is obtained without any appreciable loss in detection reliability and
with only a minor degradation of the estimation performance.
Further relaxing the constraint enables substantially larger energy savings. At $\varepsilon=50$ and $\varepsilon=75$, the selected configurations reduce the PRS energy by $70.2\%$ and $77.8\%$, respectively. The corresponding RMSE values progressively increase, as expected from the lower coherent processing gain, while the F1 score remains equal to one. Hence, the main cost of energy
reduction is paid in estimation accuracy rather than in target
detectability. 

A qualitatively different regime is reached for
$\varepsilon=100$. In this case, P2 is free to select the
minimum-energy configuration over the entire P1 feasible set, yielding an energy saving as high as $96.8\%$. Such an aggressive reduction comes, however, with a substantial sensing penalty: the range RMSE increases beyond $10$~cm, the velocity RMSE approaches $1$~m/s, and the F1 score decreases to approximately $0.5$. The latter indicates that
the extreme sparsification no longer preserves sufficiently favorable ambiguity properties, leading to spurious detections despite the true target remaining observable. The comparison with the \gls{sr} benchmark further highlights the
advantage of the proposed \gls{mr} design. Although
\emph{SR-6-12} provides range and velocity RMSE values comparable to those of the conservative P2 solution, it achieves only $23.8\%$ energy saving with respect to P1 and exhibits an F1 score of about $0.5$. In contrast, \emph{MR-6-3-0x6} simultaneously provides a larger energy reduction ($40.5\%$), comparable estimation accuracy, and reliable detection. This confirms that the additional 
degrees of freedom of the MR scheme enable sparse allocations to retain  better ambiguity properties than conventional SR schemes. 

In conclusion, Fig.~\ref{fig:barplot_snr_P2} reveals a favorable energy--performance region before the onset of severe sensing degradation. Under the considered operating condition, $\varepsilon=25$ provides a conservative yet effective operating point, achieving a substantial reduction of the PRS energy while preserving the end-to-end sensing performance of the P1 solution. For this reason,
the corresponding \emph{MR-6-3-0x6} configuration is selected for the experimental validation of Sec.~\ref{sec:exp}.

\section{5G Full-Stack Experimental Evaluation}\label{sec:exp}

In this section, the effectiveness of the proposed optimized sensing  is validated on a  5G-compliant full-stack testbed. In particular, we will adopt the same system settings of the numerical analysis in the previous section, and experimentally test the resulting optimized PRS allocations and clustering-enhanced multi-target detection.

\begin{figure}[]
    \begin{subfigure}[]{0.48\linewidth}
        \centering
        \includegraphics[width=\linewidth]{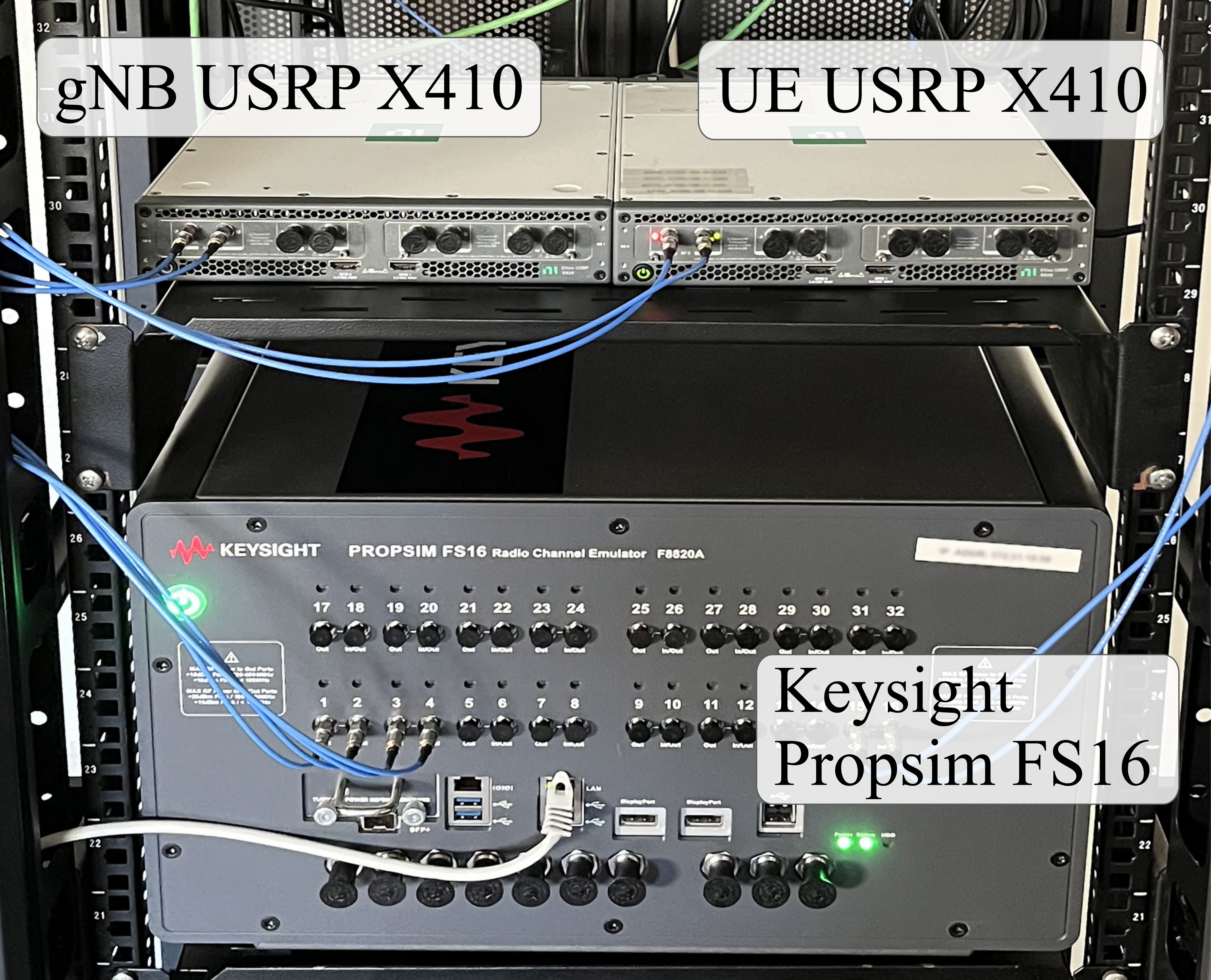}
        \caption{}
        \label{fig:foto_lab}
    \end{subfigure}
    \begin{subfigure}[]{0.48\linewidth}
        \centering
        \includegraphics[width=\linewidth]{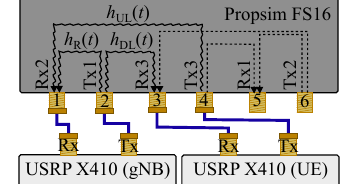}
        \caption{}
        \label{fig:connessioni}
    \end{subfigure}
    \caption{The ISAC 5G system used for the experimental evaluation. (a) hardware components, and (b) physical and virtual connections alongside the emulated channels.}
    \label{fig:testbed}
\end{figure}
\vspace{-4mm}
\subsection{Experimental ISAC 5G Testbed and Scenario Description}\label{sec:setup_testbed}
The full-stack  5G
\gls{isac} testbed is depicted in Fig.~\ref{fig:foto_lab}.
Open5GS is adopted for implementing the \gls{5gc}. The communication stack and the \gls{prs} waveform transmission are built using \gls{oai}, a standard-compliant implementation of the \gls{ran} nodes (i.e., \gls{gnb} and \gls{ue}).
Each \gls{ran} node is equipped with a USRP X410 \gls{sdr} acting as its RF front-end. 
The \gls{gnb} and \gls{ue} \glspl{sdr} are  connected via RF cables to a Keysight Propsim FS16 channel emulator, as shown in Fig. \ref{fig:connessioni}. 
We refer the reader to \cite{DownlinkISAC_Carbonara} for additional details on the testbed configuration.

The channel emulator reproduces the propagation
conditions experienced by the communication and sensing links between the base station (\gls{gnb}) and the user, i.e., $h_\text{DL}(\tau)$ and $h_\text{UL}(\tau)$, as well as the backscatter channel between the \gls{gnb} Tx and Rx ports $h_\text{R}(\tau,t)$.
Communication links between the \gls{gnb} and the \gls{ue} are modeled as single-path flat-fading channels, $h_\text{\tiny DL}(\tau)=h_\text{\tiny UL}(\tau)=\alpha_{\text{comm}}\delta(\tau - \tau_{\text{comm}})$, where $\alpha_{\text{comm}}$ is the complex path gain (capturing path loss, phase rotation, and any static shadowing) and $\tau_{\text{comm}}$ is the propagation delay of the link. 
The monostatic ISAC channel comprises both the direct
coupling between the Tx and Rx chains of the \gls{gnb}
(i.e., the \gls{si} component) and the echoes associated with the
surrounding scatterers. Consistently with Sec.~\ref{sec2::RXsignal}, we adopt a multipath channel whose time-varying impulse response is 
\begin{equation}\label{eq:multipath}
h_\text{R}(\tau,t) = \alpha^\text{SI}\delta(\tau - \tau^\text{SI}) + \sum_{i=1}^{N_\text{scat}} \alpha_i e^{j 2 \pi f_i t} \, \delta(\tau - \tau_i),
\end{equation}
where $\alpha^\text{SI}$ and $\tau^\text{SI}$ represent the complex gain and the delay of the direct path reproducing the \text{SI} between the Tx and Rx channels.
To enable sensing processing, the \gls{oai}
implementation at the \gls{gnb} is extended with a dedicated
I/Q sample acquisition module. The module collects the
time-domain transmit and receive samples over observation windows
spanning an entire 5G radio frame. Following \gls{si} estimation
and mitigation on the received signal, \gls{cp} removal and
\gls{fft} processing are performed to recover the transmitted
and received frequency-domain resource grids. These are then
processed according to the sensing pipeline developed in
Sec.~\ref{sec:5_sensing}, including range--Doppler map
generation, successive target cancellation, and the proposed
clustering strategy.

The 5G cell operates at a carrier frequency of
$f_{\mathrm{carrier}}=\SI{3949.74}{MHz}$ within the n77 band
(FR1), with a subcarrier spacing of $\Delta f=\SI{30}{kHz}$
and a nominal channel bandwidth of $\SI{100}{MHz}$. The
corresponding resource grid comprises $273$ \glspl{prb},
i.e., $N=3276$ subcarriers spanning an occupied bandwidth of
$B=N\Delta f=\SI{98.28}{MHz}$. Consistently with the numerical
assessment in Sec.~\ref{sec:numerical_results}, the
processing is performed over an observation interval of
$\SI{4}{ms}$, corresponding to eight consecutive slots and
$M=112$ OFDM symbols. The I/Q samples are acquired at a
sampling frequency of $f_s=\SI{122.88}{MHz}$, and the
\gls{si} mitigation algorithm uses the same parameters adopted in 
\cite{11442774}. The range--Doppler maps are computed with
zero-padding factors of ten along both dimensions, i.e.,
$\widetilde{N}=10N$ and $\widetilde{M}=10M$.
The output power of the SDRs was measured at approximately $\SI{0}{dBm}$. Nevertheless, following the reference scenario in \cite{3GPP_TR38765}, we assume a gNB transmit power of $P_{\mathrm{Tx}} = \SI{37}{dBm}$, and compensate for the power difference by accounting for it in the gain introduced by the emulator. 
Both the Tx and Rx sides are assumed to employ uniform planar arrays configured according to~\cite{3GPP_TR38765}, each providing a boresight gain of approximately $\SI{26.1}{dBi}$. The isolation between the \gls{gnb} transmit and receive chains is set to approximately $\SI{70}{dB}$, yielding a nominal received \gls{si} power of $\SI{-33}{dBm}$.
The sensing scenario comprises $N_{\mathrm{scat}}=3$ targets
with identical \gls{rcs} $\sigma_i=\SI{1}{m^2}$, $i=1,\ldots,N_{\mathrm{scat}}$, but different ranges and radial velocities. In particular, we set $R_1 = R_3 = \SI{80}{m}$ and $R_2 = \SI{100}{m}$, while $V_1 = V_2 = \SI{-8.33}{m/s}$ (i.e., $\SI{-30}{km/h}$, two receding bicycles or e-scooters) and $V_3 = \SI{27.78}{m/s}$ (i.e., $\SI{100}{km/h}$, an approaching car). 
The corresponding reflection coefficients $\alpha_i$ are configured in the channel emulator according to the monostatic radar link budget, accounting for the range-dependent two-way propagation loss, antenna gains, and target \gls{rcs}. Notice that the selected scenario includes targets sharing either the same range or the same radial velocity, so making the target detection and parameter estimation challenging.

To assess the effectiveness of the proposed \gls{prs} optimization strategies, we compare our approach with the following four downlink waveforms operating under the same radio frame structure and propagation conditions, and processed through the same sensing pipeline. 
\begin{itemize}
\item \emph{Comm.}: sensing is performed by reusing
    downlink communication signals under saturated traffic
    conditions, generated through an iperf3 UDP flow from
    the \gls{cn} data network towards the \gls{ue}.
\item \emph{SR benchmark}: the best SR \gls{prs} configuration according to problem P1, i.e., SR-6-12.
\item \emph{Best Allocation from P1}: the best \gls{prs} configuration according to problem P1 ($\rho = 0.2$), i.e., MR-4-4-0xD.
\item \emph{Best Allocation from P2}: the selected configuration for problem P2 ($\varepsilon = 25$), i.e., MR-6-3-0x6.
\end{itemize}

\begin{figure*}[]
    \centering
    \includegraphics[width=0.95\linewidth]{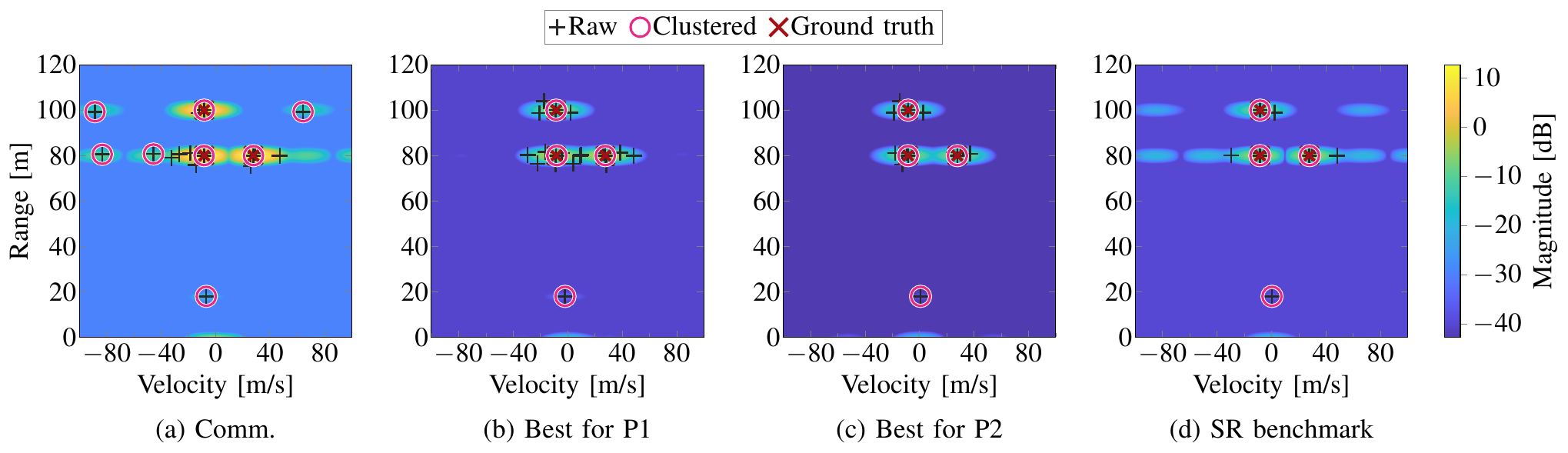}
    \caption{Experimental range-Doppler maps for the four
considered waveforms, showing ground-truth target
positions and detections before and after the proposed
clustering. Ranges below $\SI{1}{m}$ are excluded from
the detection procedure.}
    \label{fig:rd_maps}
\end{figure*}

\begin{figure}[]
    \centering
    \includegraphics[width=\linewidth]{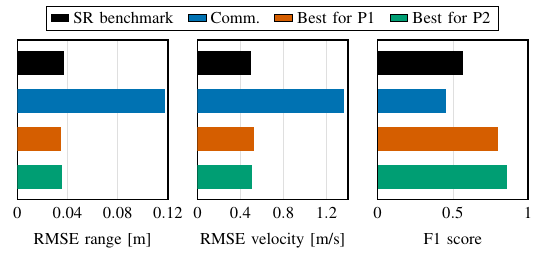}
    \caption{Experimental estimation and detection performance
for the four considered waveforms in terms of range RMSE,
velocity RMSE, and F1 score.}
    \label{fig:barplot_exp}
\end{figure}

\subsection{Experimental Results}
In the following, we present the results of the experimental campaign for the scenarios described above. 
To account for the non-idealities of the actual receiver chain, we empirically estimate the CDF of the noise from $10^4$ range-Doppler maps generated with the SDR RF transmission chain disabled. The resulting statistics are used to set the detection threshold for each waveform  according to a prescribed 
$P_{\mathrm{fa}}=10^{-3}$.

Fig.~\ref{fig:rd_maps} shows the range-Doppler maps computed based on a single frame extracted from each of the four waveforms. For each map, we report the ground-truth target positions ($\times$), the raw detections produced by the multi-target detection algorithm ($+$), and the corresponding  estimates  obtained after applying the proposed clustering strategy ($\circ$). 

Several observations can be drawn from Fig.~\ref{fig:rd_maps}.
First, irrespective of the adopted waveform, the successive
target cancellation algorithm may generate multiple detections
within the mainlobe associated with a single physical target.
This phenomenon is also evident when using the best P1
allocation. As it can be noticed, the proposed clustering
strategy effectively associates such detections with their
underlying scatterer and consolidates them into a single
centroid, thereby reducing the occurrence of
false positives without requiring modifications to the
underlying detection algorithm. Second, the impact of the time--frequency allocation on the ambiguity properties of the transmitted waveform is clearly visible. Both the Comm. and SR benchmark waveforms exhibit pronounced ambiguity replicas along the Doppler dimension (ref. Fig.~\ref{fig:rd_maps}(a) and Fig.~\ref{fig:rd_maps}(d)). 
Conversely, both the optimized
\gls{mr} allocations exhibit substantially cleaner
range-Doppler maps (ref. Fig.~\ref{fig:rd_maps}(b) and Fig.~\ref{fig:rd_maps}(c), with a more localized concentration of the
reflected signal energy around the ground-truth. Finally, a persistent spurious detection is observed across
all configurations at a range of approximately $\SI{20}{m}$
and a near-zero velocity, which is attributed to residual
\gls{si} resulting from imperfect cancellation.
 
Fig.~\ref{fig:barplot_exp} reports the range and velocity RMSE, and the F1 score, computed over 100 5G frames. 
It is evident that merely repurposing communication signals for sensing (Comm.) enables target estimation with an acceptable level of accuracy. Nonetheless, the presence of a significant number of false positives resulted in an F1 score below 0.5, thereby making the ISAC system unreliable.
This is a direct consequence of the irregular \gls{re} allocation pattern stemming from the gNB scheduler.
The adoption of \gls{prs} waveforms substantially improves
the estimation accuracy, with all three \gls{prs}-based
allocations achieving range and velocity RMSEs below
$\SI{4}{cm}$ and $\SI{0.6}{m/s}$, respectively.
Despite its favorable estimation accuracy,
the SR benchmark achieves an F1 score below $0.6$, revealing
the limitations of conventional \gls{sr} allocations in
ensuring reliable multi-target detection. This behavior is
consistent with the numerical findings of the previous section and is attributable
to the Doppler ambiguities induced by its slot-wise
periodic allocation, which limits the unambiguous velocity
interval of the resulting waveform. On the other hand, the two optimized \gls{mr} waveforms achieve F1 scores of approximately $0.8$ or higher while retaining centimeter-level range accuracy and sub-meter-per-second velocity accuracy. 

It is also interesting to compare the \gls{prs} allocation from P1 and P2. Despite employing $40.5\%$ fewer \gls{prs} \glspl{re} than the best P1 allocation, the allocation obtained through P2 for
$\varepsilon=25$ achieves almost comparable estimation and detection performance across all the considered metrics.
This result is interesting from a system-level
perspective, as it demonstrates that a substantial fraction
of the time-frequency resources dedicated to sensing can
be released for other purposes without incurring in
an appreciable sensing performance degradation.

\section{Conclusion}
In line with the \gls{isac} vision of sensing as a native service of mobile networks, 5G \gls{nr} offers standardized signals, such as PRS, that can be repurposed for sensing. 
However, 
existing PRS-based sensing approaches tend to sacrifice standard compliance without taking full advantage of the flexibility of PRS allocation. The goal of this paper was instead to propose
an optimization framework for \gls{prs}-based sensing that remains fully 3GPP-compliant. Inside this framework, we have leveraged \gls{mr} allocations, so generalizing the conventional \gls{sr} case with additional degrees of freedom for waveform design. 
To select the most appropriate \gls{prs} allocations, we have formulated two problems (P1 and P2) which respectively maximize sensing performance under a resource budget constraint and minimize energy consumption under a controlled sensing degradation.

To solve them, we have developed a mathematical formalization of the \gls{prs} parameter space. 
Subsequently, we have derived the \gls{af} associated with a standard-compliant \gls{prs} allocation, and introduced a bi-objective cost function that jointly considers \gls{af}-based metrics for target detection and a \gls{crlb}-based metric for range and velocity estimation. To overcome the fact that the \glspl{crlb} depend on unknown quantities, a suitable surrogate function is identified that preserves the relevant estimation accuracy information.
Trade-offs between the two metrics have been analyzed through the Pareto front. Since exhaustive exploration of the full parameter space is computationally intractable, we have devised practical search strategies for both \gls{sr} and \gls{mr} allocations that retain the  design degrees of freedom while substantially reducing the search space.
   As a further contribution, multi-target detection  has been enhanced with a clustering  that suppresses spurious detections within the same range--Doppler lobe.

Results have shown that the optimal \gls{mr} waveform achieves an F1 score close to one, whereas the best \gls{sr} benchmark degrades to about $0.5$ at high \gls{snr} due to ambiguity replicas, and that P2 reduces the \gls{prs} energy by $40.5\%$ without loss in detection. 
Experiments on a full-stack  5G testbed built upon OpenAirInterface, \glspl{sdr}, and an advanced channel emulator reproducing realistic propagation conditions, have confirmed these findings and the effectiveness of clustering: the optimized configurations reach F1 scores of $0.80$ (P1) and $0.86$ (P2), against $0.57$ for the \gls{sr} benchmark and $0.46$ for the communication grid, with a range \gls{rmse} below \SI{4}{cm}. 
\bibliographystyle{IEEEtran}
\bibliography{bibliography}
\end{document}